\documentclass[11pt,preprint,aps,onecolumn]{revtex4-2}
\usepackage{amsmath,amssymb,graphicx,booktabs,natbib,hyperref}
\usepackage[margin=0.9in]{geometry}
\usepackage{textgreek}
\hypersetup{colorlinks=true,linkcolor=blue,citecolor=blue,urlcolor=blue}

\newcommand{\Dt}{\Delta t}
\newcommand{\dU}{\Delta U}

\begin{document}

\title{From Caldeira-Leggett to Multiplicative Noise\\
\large State-Dependent Coupling Channels for Heavy-Tailed Financial Returns}

\author{Vaibhav Prakash}
\affiliation{Mahindra University, Hyderabad, India}
\email{vaibhav.prakash@mahindrauniversity.edu.in}

\date{\today}

\begin{abstract}
Financial returns exhibit power-law tails with an exponent near two that has resisted a convincing physical explanation. We ask whether an open-system Langevin framework rooted in Caldeira-Leggett dynamics can reproduce them, and if not, what minimal extension is needed. A three-body model of coupled airline equities driven by empirical market noise is probed in four stages against the target $\bar{\alpha} \approx 2.04$. A Gaussian equilibrium bath gives Gaussian output, confirming the baseline is internally consistent. The measured S\&P 500 bath is instead non-Gaussian, with kurtosis 16 and a Hill exponent of 2.29, which invalidates the equilibrium reservoir hypothesis. Driving the system with these empirical returns still fails to preserve heavy tails, because the linear response averages roughly thirty independent draws per relaxation time while the bath has finite variance and, under resampling, finitely many values. Only a L\'evy-stable input would be immune to this averaging and the empirical bath is not stable. Student-$t$ convolutions whose index is provably preserved below $\nu = 2$ demonstrate that this attenuation is estimator bias rather than tail loss. The additive model nevertheless fails to reproduce the mean airline exponent of 2.04 because even perfect preservation would return only the bath value of 2.29. Making the coupling state-dependent breaks the linear response and lets the output tails run heavier than the bath, and our core finding is that the \emph{timescale} of the coupling variable decides the efficiency. The slow, well-confined position coordinate reaches the target only at a coupling more than two orders of magnitude above leverage-regression estimates, and leaves the exponent untouched until the coupling is already large. The fast velocity and realized-volatility variables reach it at a coupling roughly twenty times smaller, realized volatility showing the cleanest timestep convergence. The shared bath also yields cross-stock co-exceedance ratios of seven to nine at zero direct coupling, above the level seen in the data, while the collective mode and the mean of the individual stocks have similar exponents. All results carry multi-seed uncertainty estimates.
\end{abstract}

\maketitle

\section{Introduction}
\label{sec_intro}

The empirical distribution of financial asset returns is one of the most studied and least understood objects in quantitative finance. Since the work of \citet{Mantegna1995} and \citet{Cont2001}, it has been clear that daily returns deviate systematically from Gaussian decay. Their survival distributions follow approximate power laws $P(|r|>x) \sim x^{-\alpha}$ with exponents typically between 2 and 4. This two-sided form is the convention of the literature we are summarizing. The exponents we estimate in this paper are one-sided right-tail quantities, defined precisely in Section~\ref{sec_data}. This range is consequential. For $2 < \alpha \le 4$, the variance is finite while the fourth moment is divergent or borderline, which means that Gaussian risk metrics such as Value-at-Risk can underestimate the probability of large moves by orders of magnitude. The persistence of this regularity across markets, asset classes, and time periods suggests that it reflects something fundamental about how prices are formed, but despite decades of work no single mechanism has emerged as the consensus explanation.

A rich literature has proposed candidate mechanisms. \citet{Mandelbrot1963} introduced stable Paretian distributions with infinite variance as a model for speculative price changes, and \citet{Mandelbrot1968} later developed fractional Brownian motion as a model for long-range dependence. \citet{Merton1976} modeled crashes as Poisson-distributed jumps. \citet{Engle1982} captured volatility clustering through ARCH-type conditional heteroscedasticity. The Heston stochastic volatility model \citep{Heston1993} generates non-Gaussian returns through a time-varying variance process. More recently, \citet{Gatheral2018} argued that volatility is rough, driven by fractional Brownian motion, while \citet{Bouchaud2005,Bouchaud2009} emphasized endogenous order-flow and liquidity feedback as the source of heavy tails. Each of these approaches captures some aspect of the data, but they operate at different levels of abstraction, some statistical, some dynamical, some microstructural, and none has fully displaced the others in the way that, say, the Black-Scholes model did for option pricing.

In parallel, a smaller but growing literature in econophysics has imported the machinery of open quantum systems into finance. The Caldeira-Leggett framework \citep{Caldeira1983,Breuer2002}, originally developed for dissipative quantum Brownian motion, treats a system of interest as coupled to an infinite bath of harmonic oscillators in thermal equilibrium. In the financial analogue \citep{Meng2014,Meng2019,Sapieha2024,Sapieha2025}, the market index plays the role of the Brownian particle and individual stocks form the thermal bath. Fat tails in returns are then attributed to quantum-mechanical corrections layered on top of the classical Langevin dynamics. These corrections include nonzero uncertainty bounds, back-action noise, and Wigner function distortions.

This approach is elegant, but it rests on an assumption that has, to our knowledge, never been empirically tested. The assumption is that the market bath is Gaussian and in thermal equilibrium. The Caldeira-Leggett construction builds its bath from harmonic oscillators in a Gibbs state, which makes the resulting noise exactly Gaussian and ties the friction to it through the fluctuation-dissipation theorem (FDT). If the actual market return distribution is not Gaussian, and there is overwhelming evidence that it is not, then no harmonic bath in equilibrium can reproduce it, and the construction needs to be reexamined. Moreover, even if the bath were non-Gaussian, it is not obvious that simply replacing Gaussian noise with empirical noise would preserve the input tail exponent. The Langevin equation is, at its core, a linear filter, and linear filters average. The question of whether that averaging destroys heavy tails is the central question of this paper, and if it does, what can be done about it.

We approach this question through four stages, each one designed to isolate a single mechanism. The system under test is a coupled \emph{three-body} system of strongly correlated stocks, each described by a coordinate $x_i$. The coordinate measures how far the stock's log-price sits above or below its own 20-day centered moving average, together with its conjugate momentum. The surrounding bath and its implications on the system are progressively built through each stage.

The quantity all four stages are measured against is fixed by the data rather than by the model. The three airline equities studied here have right-tail Hill exponents of $\hat{\alpha} = 2.11$, $1.86$ and $2.14$ over January 2016 to August 2026, giving a cross-sectional mean of $\bar{\alpha} \approx 2.04$. This is the target the model must reproduce. Throughout the paper ``the Hill exponent'' of a series, whether empirical or simulated, denotes one fixed statistic, stated in full in Section~\ref{sec_data}, so that the exponent reported at each stage is directly comparable to $\bar{\alpha}$ and to the others.

Stage~1 (Section~\ref{sec_stage1}) establishes the equilibrium baseline. We integrate the three-body system under Gaussian white noise with the FDT enforced, using three configurations. The first is a linear harmonic well, the second is the nonlinear double well of Eq.~\eqref{eq_doublewell} under the same white noise, and the third is that same double well driven by a colored bath with non-Markovian memory. Each tests a different candidate source of heavy tails from a Gaussian reservoir. 

Stage~2 (Section~\ref{sec_stage2}) measures the market bath directly, characterizing the marginal distribution and the memory structure of S\&P 500 returns and of the firm-specific residual returns left after removing the market component from individual stock returns, and testing the Gaussian equilibrium hypothesis against them rather than assuming it. 

Stage~3 (Section~\ref{sec_stage3}) removes the Gaussian thermal reservoir and drives the system with the empirical returns themselves, asking whether the measured tail exponent of the input survives the Langevin filter. It does not. A companion numerical experiment (Section~\ref{sec_gclt}) isolates that filtering step from the dynamics altogether by convolving controlled heavy-tailed inputs directly with the Green
function, without the equation of motion, on both sides of the variance boundary. 

Stage~4 (Section~\ref{sec_stage4}) makes the noise coupling state-dependent and compares four candidate coupling channels, namely position, instantaneous velocity, realized volatility and asymmetric downside, calibrating the position channel against empirical leverage regressions and fitting the remainder against the target, with timestep-convergence tests reported for the surviving candidates. Section~\ref{sec_3body} then sweeps the inter-stock coupling to examine the collective properties of the three-body system, namely marginal versus collective tail behavior, cross-asset tail dependence, the rate of barrier crossing, and the eigenvalue structure of the increment covariance.

All simulated quantities are reported with multi-seed uncertainty estimates combining seed variability and bootstrap confidence intervals. The results of the four stages are presented in Sections~\ref{sec_stage1}--\ref{sec_3body} and interpreted in Section~\ref{sec_discussion}, which also states the scope and limitations of what the staged design can and cannot establish.

\section{Theoretical Framework}
\label{sec_theory}

We model three interacting stocks, each described by a coordinate $x_i$ (the log-price relative to its own 20-day centered moving average, as defined in Section~\ref{sec_intro}) and momentum $p_i = m_i \dot{x}_i$. The Hamiltonian is
\begin{equation}
H_A = \sum_{i=1}^{3}\!\left[\frac{p_i^2}{2m_i} + U(x_i)\right] + \sum_{i<j} J_{ij}\,x_i x_j,
\label{eq_HA}
\end{equation}
where $U(x_i)$ is the on-site potential and $J_{ij}$ the pairwise interaction. We use a symmetric double well
\begin{equation}
U(x) = -ax^2 + bx^4,
\label{eq_doublewell}
\end{equation}
with minima at $x = \pm\sqrt{a/(2b)}$ separated by a barrier of height $\dU = a^2/(4b)$. The two wells represent regimes of trading above and below this reference level, and the barrier sets the energy scale for switching between them. We emphasize that the double-well shape is a modeling choice for the on-site dynamics, not an essential ingredient of the main result. The core finding about coupling-channel timescales requires only that $x$ be confined (slow) while $v$ is unconfined (fast), which holds for any confining potential including a single harmonic well. The double well is retained because it is the natural shape for a coordinate defined relative to a reference level it can sit above or below. We note in Section~\ref{sec_3body} that at the calibrated barrier heights the coordinate does not in fact cross between the wells, so the second minimum plays no dynamical role in the results reported here.

\begin{figure}[ht]
\centering
\includegraphics[width=0.85\textwidth]{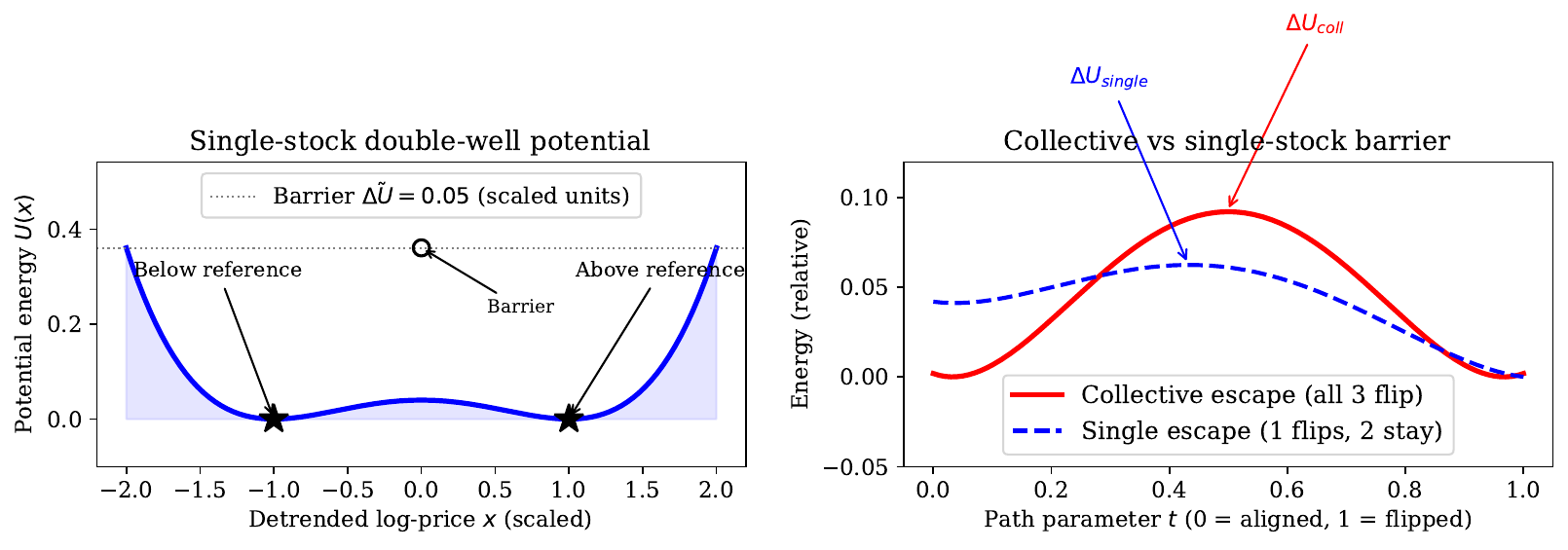}
\caption{Double-well potential. Left: single-stock potential, with minima at the two positions where the log-price sits above and below its reference level. Right: energy along a path in which all three stocks flip together, compared with one in which a single stock flips. The collective barrier is higher because inter-stock coupling must be overcome. Both panels describe the shape of the potential and not the observed dynamics, which do not cross the barrier at the calibrated heights (Section~\ref{sec_3body}).}
\label{fig:potential_profiles}
\end{figure}

\begin{figure}[ht]
\centering
\includegraphics[width=0.85\textwidth]{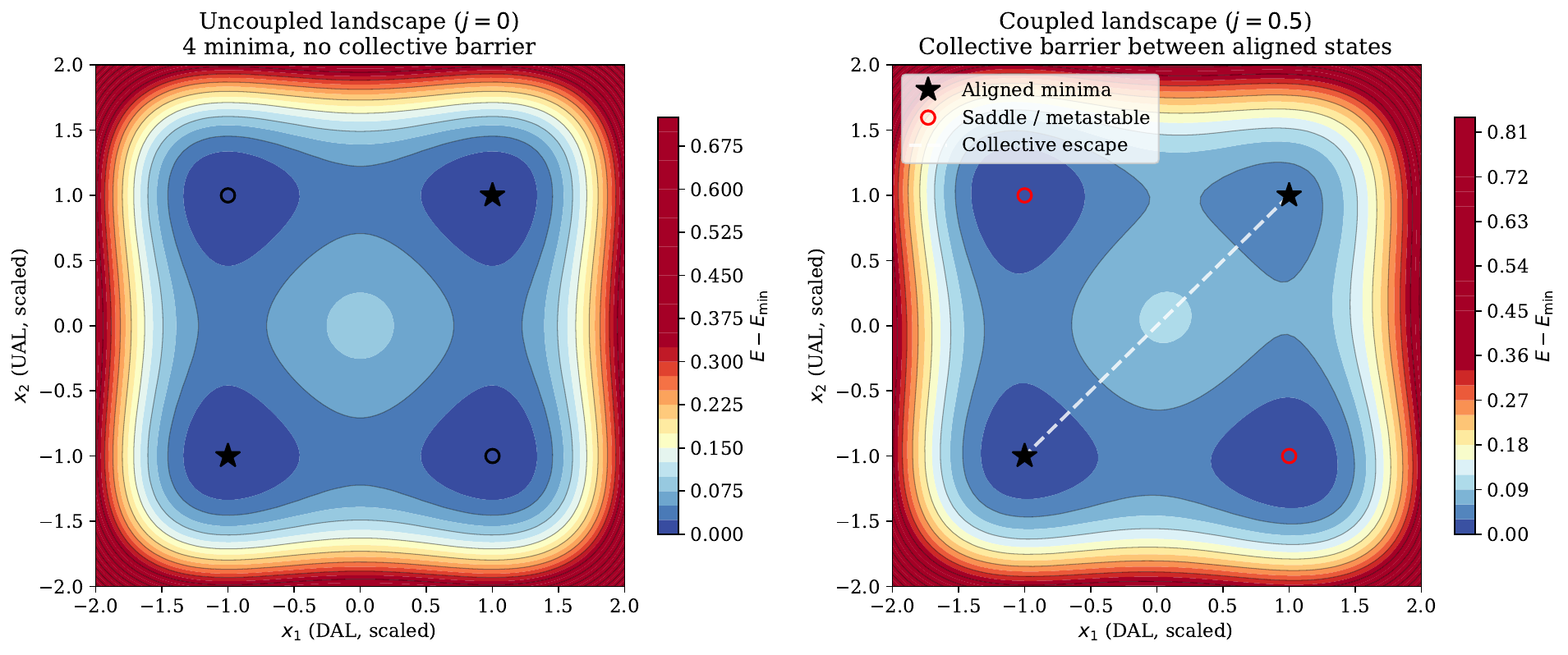}
\caption{Two-dimensional slices through the three-body potential landscape with $x_3$ fixed. Left: uncoupled ($j=0$) with four equivalent minima. Right: coupled ($j=0.5$) where aligned states become global minima.}
\label{fig:potential_landscape}
\end{figure}

Each stock couples to an external market reservoir through $\kappa_i$, identified with the market beta, which exerts a stochastic force $\kappa_i\,\xi(t)$. The equations of motion are
\begin{equation}
m_i\ddot{x}_i = -\frac{\partial U}{\partial x_i} - \sum_j J_{ij}x_j - \gamma_i\dot{x}_i + \kappa_i\,\xi(t),
\label{eq_langevin}
\end{equation}
where $\gamma_i$ is the dissipation coefficient. In the standard Caldeira-Leggett derivation, the bath is an infinite collection of uncoupled harmonic oscillators in thermal equilibrium at temperature $T$, and the fluctuation-dissipation theorem ties $\gamma_i$ to $\xi(t)$, which is zero-mean Gaussian white noise.

For the harmonic reference problem $U = \frac{1}{2}\omega^2 x^2$, the formal solution is a temporal convolution
\begin{equation}
x(t) = \int_0^t h(t-s)\,\xi(s)\,ds, \qquad h(t) \sim e^{-t/\tau},
\label{eq_convolution}
\end{equation}
where $\tau = m/\gamma$ is the relaxation time. The bath is refreshed every $\delta t_{\text{bath}}$ time units (Appendix~\ref{app_baoab}), so the number of independent noise samples averaged within one relaxation time is $n_{\text{avg}} = \tau/\delta t_{\text{bath}} \approx 30$. The double-well system is nonlinear, and its exact response is not a fixed convolution. The linearized reference, however, captures the dominant filtering behavior near the well minima where the system spends most of its time, and we verify numerically that the nonlinear system shows the same qualitative attenuation.

Whether this convolution preserves a measured tail exponent depends on three logically distinct properties, which we keep separate throughout the paper.

\emph{(i) Exact invariance under summation.} A law is \emph{stable} when a sum of independent copies reproduces the same law up to an affine change of location and scale,
\begin{equation}
X_1 + X_2 + \cdots + X_n \,\stackrel{d}{=}\, a_n X + b_n,
\label{eq_stable}
\end{equation}
for iid copies $X_i$ of a stable random variable $X$ and constants $a_n > 0$, $b_n$ \citep{Gnedenko1954,Feller1971,Samorodnitsky1994,Nolan2020}. This self-reproducing property is what makes stable laws fixed points of a linear filter. For stable input the finite-$n$ output is a rescaled copy of the input at \emph{every} scale, not only in the asymptotic tail. We make no uniqueness claim beyond this. Other families are closed under convolution in weaker senses, and the infinitely divisible laws form a much larger class. The property we actually use is Eq.~\eqref{eq_stable}.

\emph{(ii) Domain of attraction.} A distribution with regularly varying tails of index $\nu < 2$ lies in the domain of attraction of the $\nu$-stable law, not the Gaussian one. Normalized sums converge to $S_\nu$ and the asymptotic tail index $\nu$ is preserved. Finite-variance distributions lie in the Gaussian domain of attraction. Finite variance is sufficient but not necessary, and normal attraction is characterized more generally by a slowly varying truncated second moment, which admits some infinite-variance laws. Non-stability by itself therefore does \emph{not} imply a drift toward Gaussian behavior. A Student-$t$ law with $\nu < 2$ is not stable, yet it is attracted to the $\nu$-stable law and retains its index. More generally, for subexponential distributions the asymptotic tail index is preserved under finite summation.

\emph{(iii) Finite-threshold estimator behavior.} The Hill estimator, operating at finite sample sizes and threshold fractions of 5--20\%, measures a blend of central-body and intermediate-tail behavior rather than the asymptotic index. This blend can shift substantially under filtering even when the asymptotic index is untouched, because convolution reshapes the intermediate region where the estimator draws most of its order statistics.

These three layers must not be conflated. Layer (ii) governs the empirical bath used in this paper, which has finite variance (Section~\ref{sec_stage2}) and, under the iid resampling scheme of Section~\ref{sec_data}, bounded support. It is unambiguously in the Gaussian domain of attraction, so the drift of its filtered output toward Gaussian behavior is exactly what the classical central limit theorem predicts. Layer (iii) is the additional effect we document in Section~\ref{sec_gclt}. Even for non-stable heavy-tailed inputs whose asymptotic index is provably preserved, the finite-threshold Hill estimate of the filtered output lies above that of the input. Only stable inputs show no shift at all, because only they satisfy Eq.~\eqref{eq_stable}. Throughout this paper, ``attenuation'' refers to layer (iii), the upward bias of the finite-threshold Hill estimate under filtering, and never to destruction of an asymptotic power-law index.

To prevent this attenuation, the noise coupling must be made state-dependent,
\begin{equation}
m_i\ddot{x}_i = -\frac{\partial U}{\partial x_i} - \sum_j J_{ij}x_j - \gamma_i\dot{x}_i + \kappa_i(\mathbf{x},\mathbf{v})\,\xi(t).
\label{eq_langevin_mult}
\end{equation}
Under multiplicative coupling, the trajectory becomes an implicit functional of the noise history, and the effective convolution weights become non-stationary and correlated. This violates the iid linear-sum assumptions underlying the elementary CLT and allows heavy tails to persist or emerge, though more general central limit theorems may still apply to suitably defined functionals of the trajectory. The physics of multiplicative and state-dependent stochastic processes has been studied extensively in the statistical mechanics literature \citep{Horsthemke1984,Schenzle1982}, and the connection to heavy tails in economic quantities is long established. \citet{Takayasu1997} showed that a randomly amplified Langevin system with additive noise produces stationary power-law fluctuations, and gave necessary and sufficient conditions for it. \citet{Sornette1997} obtained the same behavior for multiplicative processes repelled from zero, and were careful to separate the asymptotic tail from what the central limit theorem governs. \citet{Bouchaud2000} applied the mechanism to wealth distributions, and \citet{Huang2007} built a Langevin description of index log-returns in which the heavy tails are attributed to the form of the diffusion coefficient. A recurring conclusion of that literature is that multiplicative noise yields power laws whose exponents are not universal but vary continuously with the model parameters, which is what the sweeps in Section~\ref{sec_stage4} also show.

We therefore do not claim that multiplicative coupling generates heavy tails, which is known. What we examine is a question that this literature leaves open, namely which state variable the coupling should act through. In a system where the output is a temporally filtered version of the driving noise, the multiplier is itself a time series, and whether it varies quickly or slowly relative to the averaging window turns out to decide how much coupling is needed. That comparison across channels is the contribution of Section~\ref{sec_stage4}.

\section{Empirical Data and Bath Construction}
\label{sec_data}

The empirical system consists of three major US airline equities. These are Delta Air Lines (DAL), United Airlines Holdings (UAL), and Southwest Airlines (LUV). These assets are strongly correlated (Pearson coefficients 0.69--0.88 in detrended log-prices) and together represent about 0.27\% of the S\&P 500, so their feedback on the broader market is negligible and they function as genuine test particles. Daily adjusted log-prices cover January 2016 through August 2026 (2669 trading days). The empirical right-tail Hill exponents of these three stocks are $\hat{\alpha} = 2.11, 1.86, 2.14$, with a cross-sectional mean of $\bar{\alpha} \approx 2.04$. This is the target introduced in Section~\ref{sec_intro}, and we now state precisely what statistic it is.

Equity returns are asymmetric, so the choice of tail is not immaterial. Stated in full, ``the Hill exponent'' of a series means the estimator of Appendix~\ref{app_hill} applied to the upper order statistics of the \emph{signed} series, that is, the right tail, with the reported value taken as the median across threshold fractions $k/N \in \{5, 10, 15, 20\}\%$. The target $\bar{\alpha} \approx 2.04$ is this statistic evaluated on the signed daily log-returns of each stock and averaged across the three. The simulated exponents reported in every subsequent section are the identical statistic, evaluated on the signed increments $\Delta X_i$ of the model coordinate. Target and model output are therefore computed with the same one-sided definition, the same threshold protocol, and the same plateau convention, and no rescaling between one-sided and two-sided conventions is involved anywhere in the comparison. Where a two-sided quantity is used for a different purpose, as in the co-exceedance statistics of Section~\ref{sec_3body}, we say so explicitly. Left-tail estimates for the same three stocks are $\hat{\alpha}_{\text{left}} = 2.15, 2.02, 2.02$. The right tail is used as the target because it is the convention adopted for the model output as well, and the qualitative conclusions do not depend on the choice.

The market bath is the S\&P 500 index return series. The raw-return autocorrelation is near zero (Figure~\ref{fig:bath_ac}, left), the full-sample lag-one value is $-0.142$ (dominated by the 2020 pandemic spike), and excluding March--August 2020 gives $-0.024$, which falls within the two-sigma bound $2/\sqrt{N} \approx 0.04$. But near-zero linear autocorrelation does not establish that the bath is iid. Both $|r_t|$ and $r_t^2$ exhibit substantial dependence through volatility clustering, a well-known feature of financial returns. In the simulation, the bath is implemented by resampling with replacement from the empirical daily-return distribution at each bath-refresh interval. This iid marginal-resampling construction is a deliberate modeling choice. It strips away all temporal dependence, including volatility clustering, and treats the daily return marginal as the fundamental noise amplitude. It is not a claim that the empirical market is memoryless. A useful robustness check would compare iid resampling against chronological returns and block bootstrap. We leave this to future work.

We also construct a colored bath from the transient price-impact propagator $G(\tau)$ estimated from 21 days of Bitcoin aggregate trade flow at 60-second resolution (30\,240 intervals), following the spectral method of \citet{Gatheral2011} (Figure~\ref{fig:bath_ac}, right). The kernel decays sub-Ohmically as $G(\tau) \sim \tau^{-0.084}$. This colored bath serves only as a controlled illustration of how non-Markovian memory can be extracted from order-book data and injected into the Langevin framework. Its connection to the principal equity conclusions is limited, and all main results use the white bath.

Physical parameters entering the Langevin system come from a mix of empirical estimation, phenomenological construction, and explicit modeling choices, summarized in Appendix~\ref{app_params} (Table~\ref{tab_param_sources}). The coupling $\kappa_i$ is the OLS market beta. The inter-asset coupling $J_{ij}$ matches empirical cross-correlations. The relaxation time $m_i/\gamma_i$ is extracted from the lag-one velocity autocorrelation via the Ornstein-Uhlenbeck relation with $\Delta t_{\text{lag}} = 1$ day. The autocorrelation fixes the ratio $m/\gamma$, not $m$ and $\gamma$ individually, and $\gamma_i$ is then assigned from a variance-ratio relation as a phenomenological normalization. The barrier $\dU$ is estimated from regime-switching frequency via a Kramers ansatz. The physical relaxation times span 0.28 to 1.00 days (Table~\ref{tab_params}). We impose a common effective damping $\Gamma_{\text{eff}} = 1/\tau = 3.33$ ($\tau = 0.3$, $n_{\text{avg}} = 30$ at $\delta t_{\text{bath}} = 0.01$, Table~\ref{tab_scaled}), which is a modeling choice rather than a purely empirical calibration. We verify robustness by sweeping $n_{\text{avg}}$ from 3 to 300 (Section~\ref{sec_stage3}).

\section{Stage 1: The Caldeira-Leggett Equilibrium Baseline}
\label{sec_stage1}

We integrate the three-body double-well system using the BAOAB Langevin velocity-Verlet scheme \citep{Leimkuhler2013}, driven by Gaussian white noise whose variance matches the S\&P 500, with damping and diffusion coupled through the FDT. Linear, nonlinear, and colored-noise configurations are all evaluated.

\begin{figure}[ht]
\centering
\includegraphics[width=0.85\textwidth]{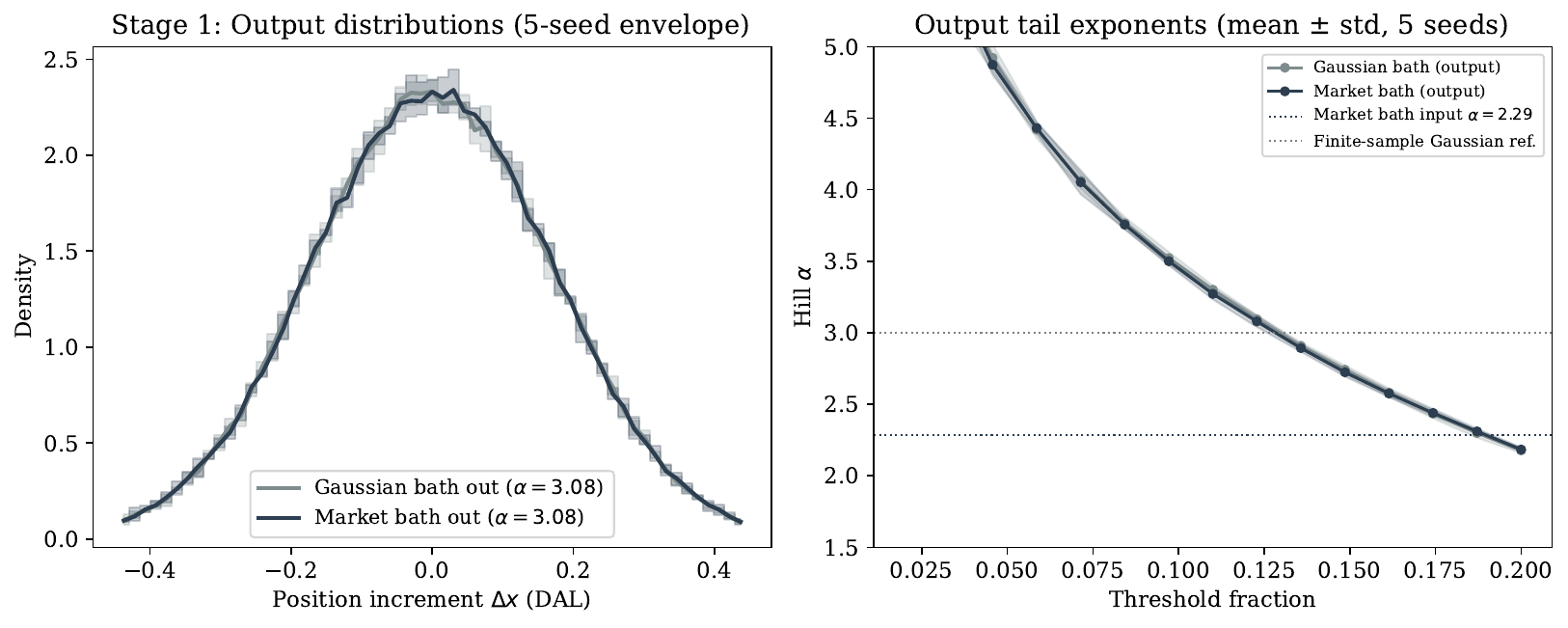}
\caption{Stage 1 baseline. Left: output distributions for the Gaussian bath and for a market-driven bath with the FDT still enforced (5-seed envelope). Right: Hill exponent of the output against threshold fraction for the same two configurations. Both sit at the finite-sample Gaussian reference near $\alpha \approx 3$ over the central part of the range. The market-driven configuration here retains the thermal background and is not the Stage 3 result of Section~\ref{sec_stage3}.}
\label{fig:stage1}
\end{figure}

In every configuration, the output increments are Gaussian with excess kurtosis statistically indistinguishable from zero (Figure~\ref{fig:stage1}). The Hill estimator returns $\hat{\alpha} \approx 3.0 \pm 0.1$, which is the finite-sample Gaussian reference for our sample sizes and threshold range (Appendix~\ref{app_hill}), a diagnostic artifact of fitting a power law to an exponential tail, not a real tail exponent. The conclusion is straightforward. Neither the double-well nonlinearity nor colored non-Markovian memory generates heavy tails when the underlying reservoir is Gaussian. Any heavy tails appearing in subsequent stages must come from the noise properties or the non-equilibrium coupling, not from the potential landscape alone.

\section{Stage 2: Non-Gaussian Statistics of the Empirical Market Bath}
\label{sec_stage2}

\begin{figure}[ht]
\centering
\includegraphics[width=\textwidth]{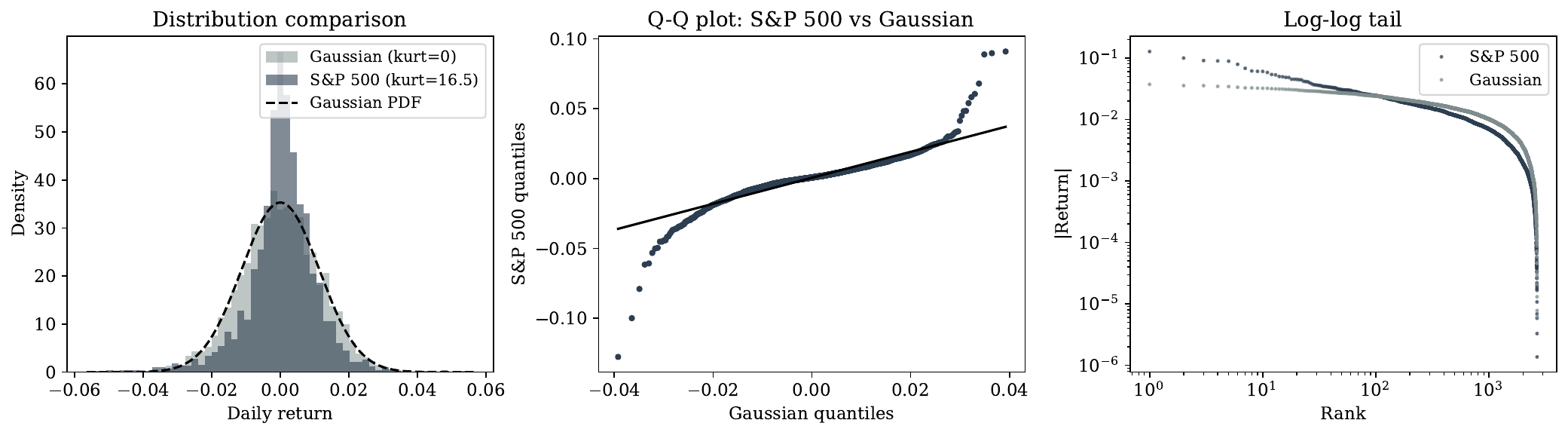}
\caption{The market bath is not Gaussian. Left: S\&P 500 histogram versus matched Gaussian. Center: Q-Q plot showing clear departure. Right: rank plot of $|r|$ for the S\&P 500 against a matched Gaussian, shown as a two-sided visualization of the tail. No fit is drawn. The quoted $\hat{\alpha} = 2.29$ used throughout the quantitative analysis is the one-sided right-tail estimate of the signed series defined in Section~\ref{sec_data}, not a fit to this panel.}
\label{fig:bath_dist}
\end{figure}

Over the full 2669-day sample, S\&P 500 daily returns exhibit a sample kurtosis of 16.5 (dropping to 6.3 when the COVID window is excluded), a skewness of $-0.67$, and a Hill tail exponent $\alpha = 2.29$ with a bootstrap 95\% confidence interval of $[2.11, 2.52]$ (Figure~\ref{fig:bath_dist}). The Jarque-Bera test rejects normality with $p < 10^{-10}$.

We must be careful about what $\alpha = 2.29$ means. The kurtosis drops by a factor of 2.6 once COVID is removed, which tells us that the extreme observations driving the tail estimate are concentrated in a small number of crisis periods. A sample of 2669 daily observations is modest for asymptotic tail analysis, and we have not performed a full pre-COVID, COVID, post-COVID, and rolling-window decomposition, nor separated positive and negative tails. The quoted value should be read as an aggregate finite-sample effective exponent, not a stable asymptotic property of the return generating process. The conclusion that the bath is non-Gaussian is robust, but the precise number may shift across subsamples and tail directions.

To characterize the tail more carefully, we perform several complementary checks (Appendix~\ref{app_hill}). Maximum-likelihood Pareto fits give $\hat{\alpha}_{\text{MLE}} = 2.85$ ($k = 133$, KS $p = 0.95$) and $2.48$ ($k = 266$, KS $p = 0.04$). The fit is acceptable at the 5\% threshold and marginal at 10\%. A Student-$t$ fit to the full sample yields $\nu = 2.61$ (AIC $= -17289$ versus $-16350$ for Gaussian), strongly favoring a heavy-tailed model. The positive and negative tails are asymmetric. Under the plateau protocol used throughout the paper (median across $k/N \in \{5,10,15,20\}\%$), $\hat{\alpha}_{\text{right}} = 2.29 \pm 0.20$ and $\hat{\alpha}_{\text{left}} = 1.72 \pm 0.15$. At a single $5\%$ threshold the same estimator gives $2.83$ and $2.35$. The quoted bath exponent $\alpha = 2.29$ is the right-tail plateau value, so it coincides with $\hat{\alpha}_{\text{right}}$ by construction. The left tail is the heavier of the two under either protocol, reflecting the well-known negative skewness of equity returns, and the strong dependence of both numbers on the threshold fraction is itself an illustration of the finite-threshold sensitivity discussed in Section~\ref{sec_gclt}.

\begin{figure}[ht]
\centering
\includegraphics[width=0.85\textwidth]{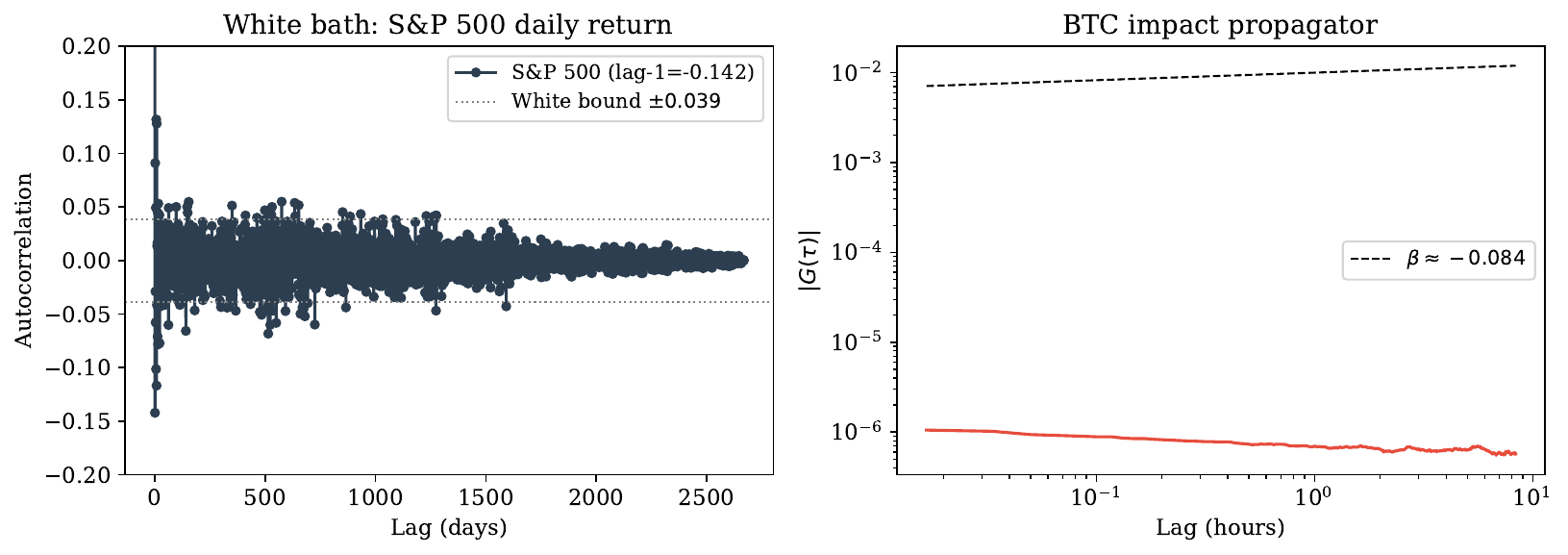}
\caption{Bath memory structure. Left: S\&P 500 autocorrelation (full-sample $-0.142$, ex-COVID $-0.024$ within the white-noise bound). Right: BTC impact propagator, sub-Ohmic with slope $\beta \approx -0.084$.}
\label{fig:bath_ac}
\end{figure}

There is a useful distinction here between temporal correlation and marginal distribution (Figure~\ref{fig:bath_ac}). The S\&P 500 bath has weak raw-return autocorrelation but a non-Gaussian marginal, while the Bitcoin propagator bath is colored in time but Gaussian in marginal. These are independent properties, and the Langevin framework treats them separately. The bath spectral density controls temporal memory, while the marginal distribution controls tail behavior.

\begin{figure}[ht]
\centering
\includegraphics[width=0.85\textwidth]{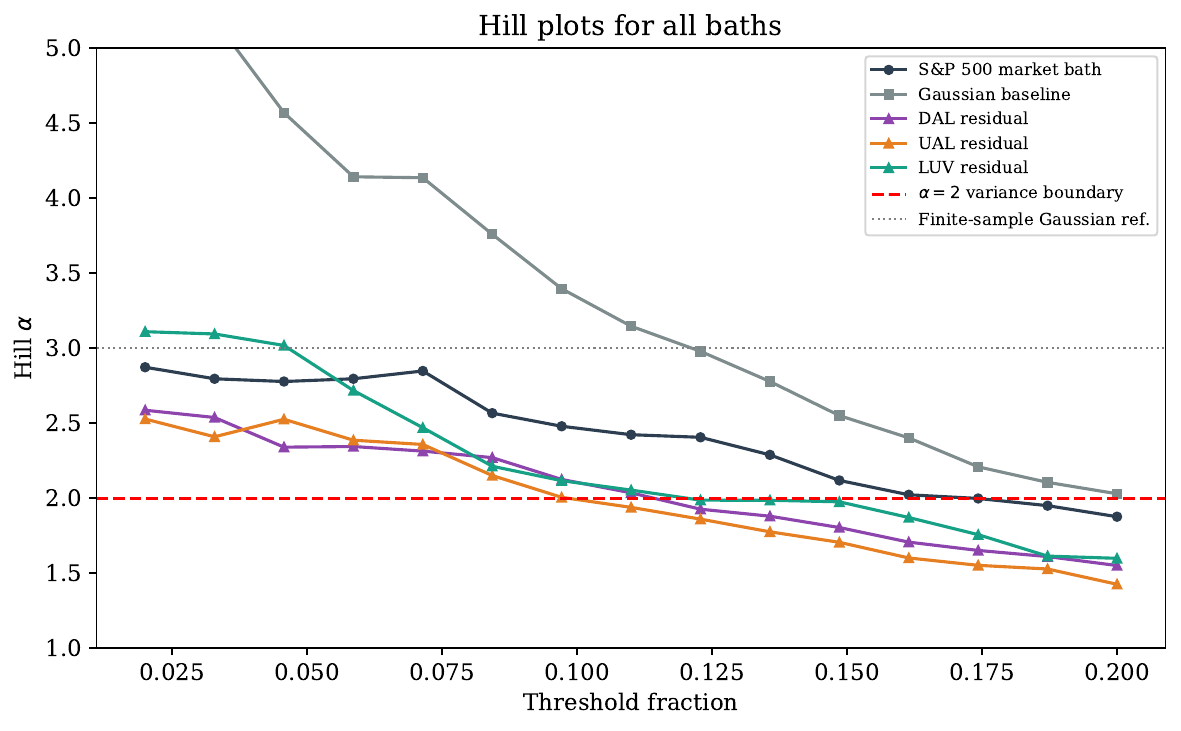}
\caption{Hill plots for all baths. Every curve declines with the threshold fraction, so the quoted exponents are the medians across $5$--$20\%$ rather than plateau values. The S\&P 500 curve passes through $\alpha \approx 2.3$ near the middle of that range and the Gaussian baseline through $\alpha \approx 3$, the finite-sample Gaussian reference. Idiosyncratic residuals fall below 2 for two stocks. The red line marks the variance boundary at $\alpha = 2$.}
\label{fig:hill}
\end{figure}

\begin{figure}[ht]
\centering
\includegraphics[width=0.85\textwidth]{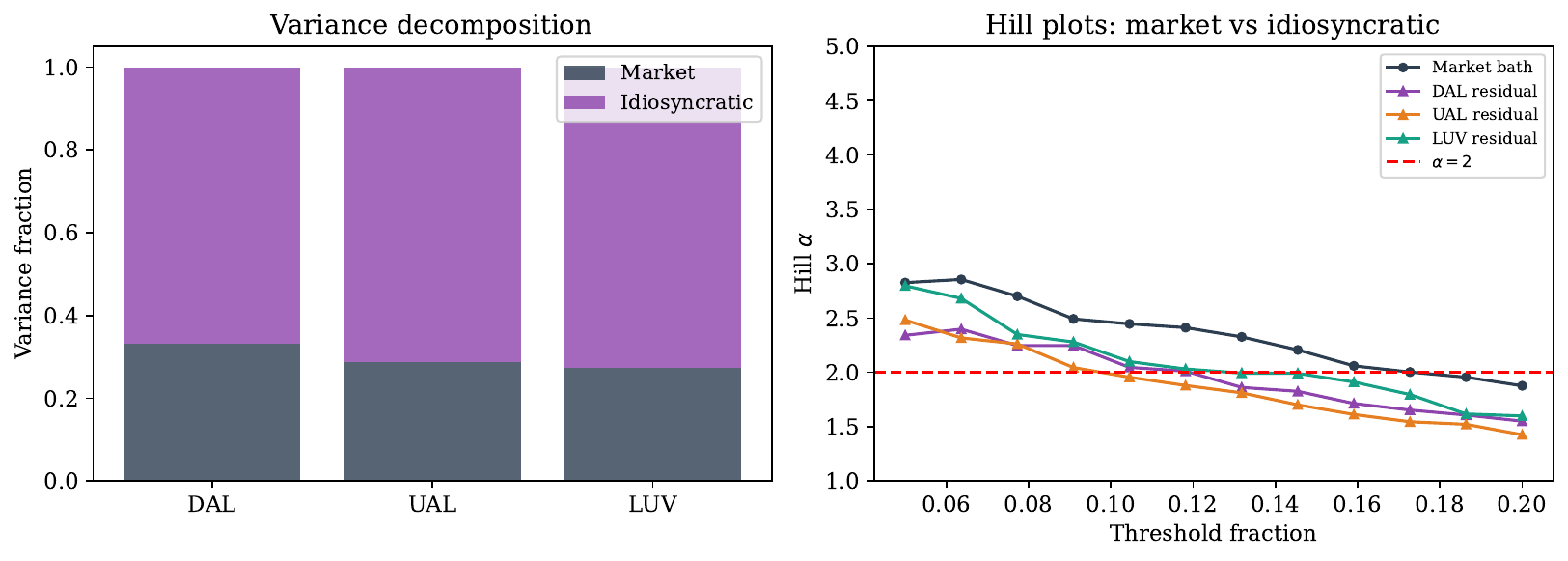}
\caption{Left: variance decomposition of airline returns into market and idiosyncratic components. Right: Hill plots for the market bath and three idiosyncratic residuals.}
\label{fig:idio}
\end{figure}

Decomposing airline returns into systematic and idiosyncratic components via $r_i = \beta_i r_{\text{mkt}} + \epsilon_i$ reveals that the residuals account for roughly 70\% of total return variance and have tail exponents $\alpha \approx 1.84$ to $2.04$, heavier-tailed than the aggregate market \citep{Campbell2001} (Figure~\ref{fig:idio}). This is consistent with the idea that idiosyncratic shocks such as earnings surprises, litigation and management changes are more extreme than the diversified market index. The Hill plots for all baths are shown in Figure~\ref{fig:hill}.

The central finding of this stage is that the Caldeira-Leggett assumption of a Gaussian equilibrium bath is not just an approximation but is empirically wrong. The bath is therefore not the harmonic reservoir in a Gibbs state that the Caldeira-Leggett derivation requires, and the fluctuation-dissipation theorem cannot be formally justified along that route. This does not by itself establish that the market is out of equilibrium, which is a stronger claim than a marginal distribution alone can support.

\section{Stage 3: Breakdown of the FDT and Linear Filtering}
\label{sec_stage3}

\begin{figure}[ht]
\centering
\includegraphics[width=0.85\textwidth]{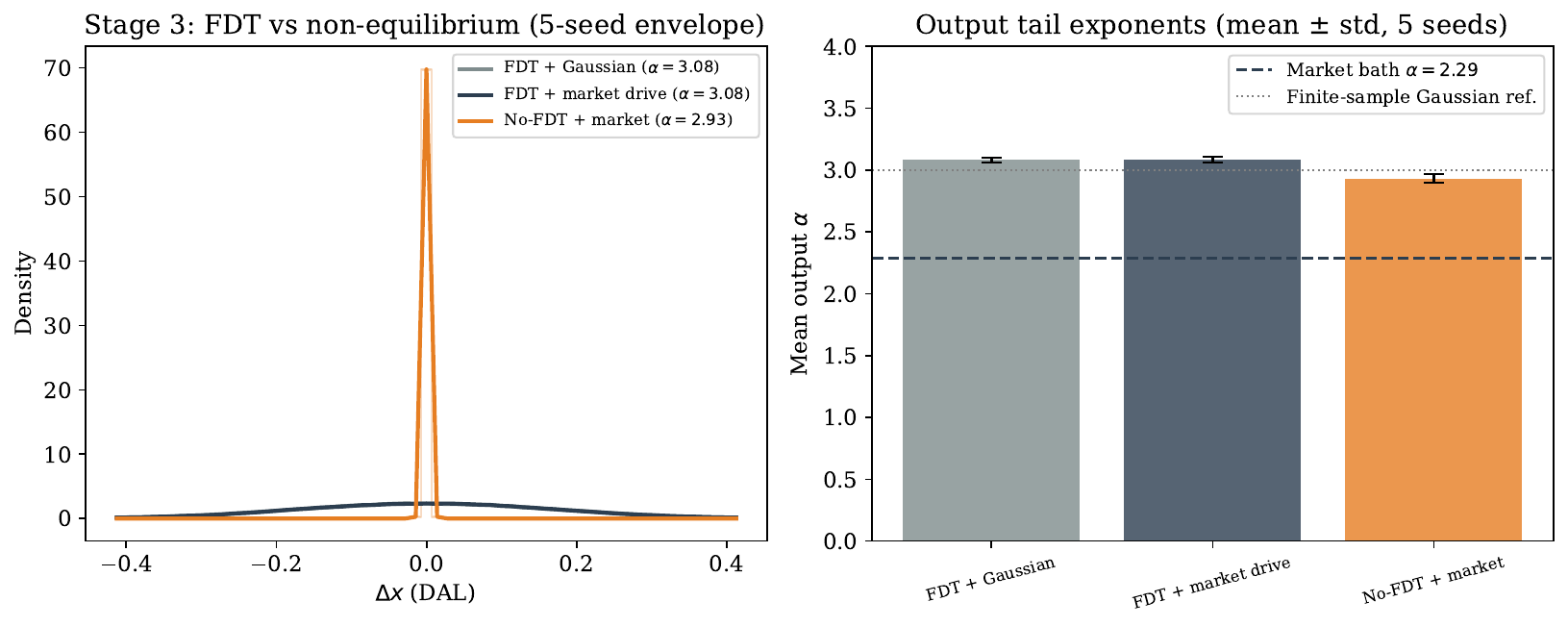}
\caption{Stage 3. Left: output distributions for three configurations (5-seed envelope). Right: mean output tail exponents with error bars. Replacing the thermal background with empirical returns does not rescue the tails.}
\label{fig:stage3}
\end{figure}

If the bath is not Gaussian, the natural next question is whether replacing the Gaussian thermal noise with empirical non-Gaussian one is enough to produce heavy tails. Removing the Gaussian bath and driving the system with only the resampled S\&P 500 returns yields an output exponent of $\alpha \approx 2.94 \pm 0.03$ (5-seed average) with near-zero excess kurtosis (Figure~\ref{fig:stage3}). Replacing the thermal background with empirical returns does not rescue the tails.

The reason lies in the structure of the Langevin impulse response. The linearized response is a weighted moving average over $n_{\text{avg}} \approx 30$ samples. Two properties of the driving noise matter here, and both point the same way for this particular bath. First, the empirical market return distribution has finite variance (its fitted exponent $\alpha = 2.29$ exceeds 2), and the simulation resamples with replacement from the observed 2669-point sample, so the noise actually injected has bounded support and finite moments of every order. It therefore lies in the Gaussian domain of attraction. Averaging over $n_{\text{avg}}$ draws genuinely does push the output toward Gaussian behavior. This exactly what the classical Central Limit theorem requires. Second, the distribution is not stable, so it does not satisfy Eq.~\eqref{eq_stable}. This means that no finite-$n$ rescaling reproduces its shape. At thresholds of 5 to 20 percent the Hill estimator is not reading the asymptotic tail. Most of its order statistics come from the bulk and the region just beyond, which is what convolution reshapes. It therefore reports a thinner tail for the filtered output than for the input, while the asymptotic index is untouched. The second property is the one that generalizes beyond finite-variance baths, and Section~\ref{sec_gclt} isolates it.

We verify this mechanism by sweeping the averaging width $n_{\text{avg}} = \tau/\delta t_{\text{bath}}$ (Figure~\ref{fig:stage4}, right panel). At $n_{\text{avg}} = 3$, the output exponent is $\alpha = 2.68$ (attenuation ratio 1.17). At $n_{\text{avg}} = 30$, it rises to $2.92$ (ratio 1.27). At $n_{\text{avg}} = 300$, it reaches $3.11$ (ratio 1.36). As a further test, we drive the system with idiosyncratic residuals, whose fitted right-tail Hill exponent is $\hat{\alpha} \approx 1.84$. The empirical resampled residuals still attenuate to $\hat{\alpha} \approx 3.0$, while a synthetic L\'evy-stable generator with $\alpha = 1.84$ preserves the output exponent with a ratio of 0.998, confirming the GCLT for stable noise.

The resampled idiosyncratic residuals and the synthetic L\'evy-stable generator share a fitted exponent of $\hat{\alpha} = 1.84$, yet the filter raises the first to
  $\hat{\alpha} \approx 3.0$ and leaves the second unchanged. The fitted exponent is therefore not what determines the outcome. What the comparison cannot do is say
  why. The two inputs differ in two respects simultaneously, since the residuals are bounded and not stable while the generator has genuinely infinite variance and is
  stable, and they are drawn from different distribution families, so part of the divergence may be an artifact of that substitution rather than a property of the
  filter. Section~\ref{sec_gclt} is constructed to remove both objections. It sets the dynamics aside and convolves controlled inputs directly with the Green
  function, and it varies a single family across the variance boundary instead of exchanging one family for another. The Student-$t$ serves this purpose because its
  asymptotic index is known analytically and is preserved under summation below $\nu = 2$, so any upward shift in the Hill estimate there can only be estimator bias.

\section{Finite-Sample Tail Attenuation Under Linear Filtering}
\label{sec_gclt}

To isolate the estimator effect from the full nonlinear dynamics, we convolve iid heavy-tailed noise directly with the Green function $h(t) = e^{-t/\tau}$ across a range of input exponents. We use the Student-$t$ distribution with $\nu = \alpha_{\text{in}}$ as a single family spanning both sides of the variance boundary $\nu = 2$. This avoids any artificial discontinuity from switching distribution families. The Student-$t$ survival tail decays as $x^{-\nu}$, so the asymptotic tail index equals $\nu$ throughout. Student-$t$ is the right probe for layer (iii) of Section~\ref{sec_theory}. It is regularly varying, so for $\nu < 2$ its asymptotic index is provably preserved under finite summation and it lies in the domain of attraction of the $\nu$-stable law, yet it is not itself stable and so does not satisfy Eq.~\eqref{eq_stable}. Any shift we observe for $\nu < 2$ is therefore an estimator effect at finite thresholds, not a change in the asymptotic exponent. We separately verify the GCLT for $\alpha < 2$ using L\'evy-stable distributions.

\begin{figure}[ht]
\centering
\includegraphics[width=0.95\textwidth]{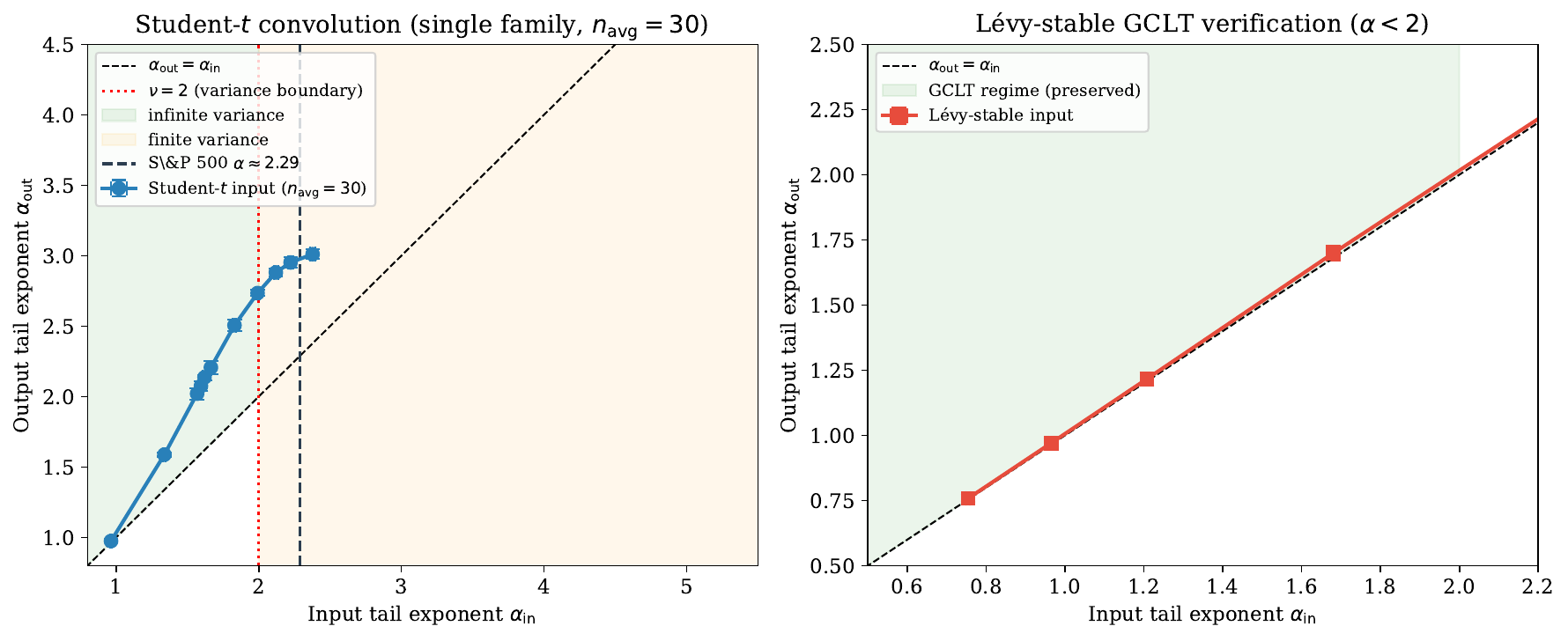}
\caption{Finite-sample tail attenuation under linear convolution. Left: Student-$t$ across the $\nu = 2$ boundary (single distribution family). Right: L\'evy-stable GCLT verification for $\alpha < 2$. Error bars combine seed variability and bootstrap CI in quadrature (5 seeds).}
\label{fig:gclt}
\end{figure}

For Student-$t$ inputs, the finite-threshold Hill estimate of the convolution output exceeds that of the input across the whole range, and the deviation grows as $\nu$ increases through 2 (Figure~\ref{fig:gclt}, left panel). Above $\nu = 2$ the input has finite variance and is in the Gaussian domain of attraction, so both effects operate. Below $\nu = 2$ the asymptotic index is preserved by regular variation, yet the estimated exponent still lies above the diagonal, because Student-$t$ is not a fixed point of the convolution and the filter reshapes the intermediate region from which the 5--20\% order statistics are drawn. Only the L\'evy-stable family shows no shift, as the right panel confirms. For L\'evy-stable inputs ($\alpha < 2$) the output exponent matches the input with a ratio of 1.00 (Figure~\ref{fig:gclt}, right panel).

The correct reading of this figure is therefore narrow. Exact finite-scale shape preservation under filtering occurs for stable inputs, whereas non-stable heavy-tailed inputs can show substantial finite-threshold Hill bias after filtering even when their asymptotic index is untouched. The averaging operation is common to every case considered, and the cases differ only in its effect. For the regularly varying inputs employed here it preserves the
asymptotic index and displaces only the finite-threshold estimate. We therefore make no claim that filtering destroys the tail index of non-stable inputs in general. The empirical market bath at $\hat{\alpha} = 2.29$ sits in the finite-variance regime, where the estimator bias and the genuine Gaussian-domain convergence act together.

A further limitation of the additive configuration follows from these results and does not depend on which of the two effects dominates. Across every case examined in this section the filter shifts the Hill estimate upward or leaves it unchanged, and in no case does it return a heavier tail than the noise driving it. The bath value of $\hat{\alpha} = 2.29$ is therefore a floor on the additive output exponent, and the airline target of $\bar{\alpha} \approx 2.04$ lies below that floor. No additive configuration driven by this bath can reach the target, even with the estimator bias removed entirely. This is consistent with the decomposition of Section~\ref{sec_stage2}, where the idiosyncratic residuals carry roughly 70\% of airline return variance and have exponents of 1.84 to 2.04, heavier tailed than the market bath itself.

Having established that the measured attenuation reflects finite-threshold estimator bias for non-stable inputs, compounded by genuine Gaussian-domain convergence for the finite-variance empirical bath, we now ask how to overcome it.

\section{Stage 4: Multiplicative Noise and State-Dependent Coupling}
\label{sec_stage4}

Stage~3 showed that replacing the thermal background entirely with empirical returns (additive) does not preserve the tail exponent. We now ask whether making the noise coupling state-dependent can overcome this attenuation, while keeping the FDT fully removed so the system is driven purely by empirical returns with multiplicative coupling.

\begin{figure}[ht]
\centering
\includegraphics[width=0.85\textwidth]{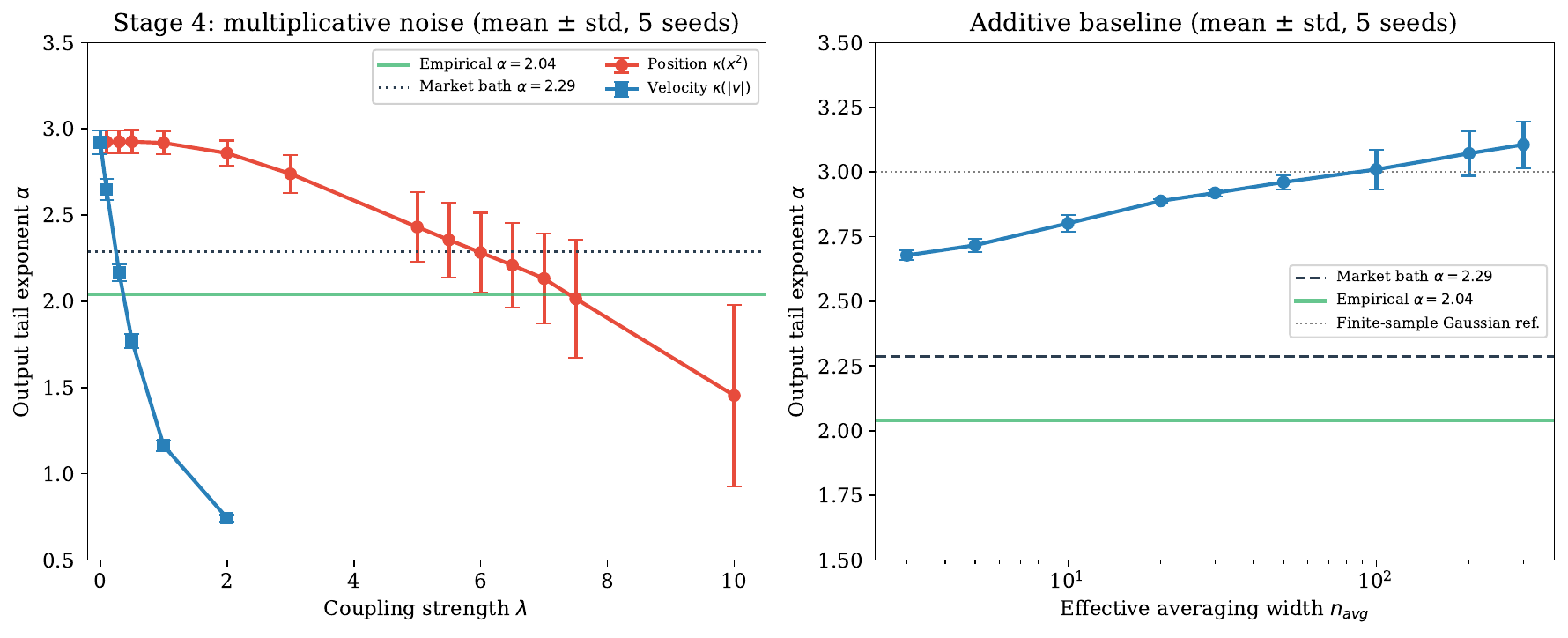}
\caption{Stage 4. Left: output tail exponent versus multiplicative coupling $\lambda$ for the position and velocity channels (5-seed mean $\pm$ combined error). The velocity channel reaches the empirical target at $\lambda \approx 0.36$ and the position channel at $\lambda \approx 7.40$, a separation of about a factor of twenty. The velocity curve terminates at $\lambda = 2$ because the dynamics overflow beyond that point. Right: additive baseline attenuation versus averaging width $n_{\text{avg}}$.}
\label{fig:stage4}
\end{figure}

We begin with quadratic position-dependent coupling
\begin{equation}
\kappa_i(\mathbf{x}) = \kappa_{0,i}\!\left(1 + \lambda\,\frac{x_i^2}{\langle x_i^2\rangle}\right),
\label{eq_kappa_quad}
\end{equation}
where $\lambda$ is the feedback intensity. The response of the position channel is not gradual (Figure~\ref{fig:stage4}, left panel). The output exponent is unchanged from the additive baseline of $2.92$ at $\lambda = 0.1$, $0.3$, $0.5$ and $1.0$, and only begins to fall beyond $\lambda \approx 2$, reaching $2.86$, $2.74$, $2.43$ and $1.45$ at $\lambda = 2$, $3$, $5$ and $10$. A finer sweep on a half-unit grid between $\lambda = 5$ and $\lambda = 8$ gives $2.36$, $2.28$, $2.21$, $2.13$ and $2.02$ at $\lambda = 5.5$, $6$, $6.5$, $7$ and $7.5$, so the cross-sectional mean crosses the empirical target of $2.04$ at $\lambda \approx 7.4$. At $\lambda = 7.5$ the exponent is $1.99$ and the output has an excess kurtosis of $25.2$. The uncertainty also grows across this range, from $\pm 0.07$ at small $\lambda$ to $\pm 0.53$ at $\lambda = 10$. Position coupling can generate fat tails, but only at a coupling strength far above anything the data supports.

\subsection{Empirical Anchoring and Fast-Timescale Coupling Channels}
\label{sec_leverage}

\begin{figure}[ht]
\centering
\includegraphics[width=0.85\textwidth]{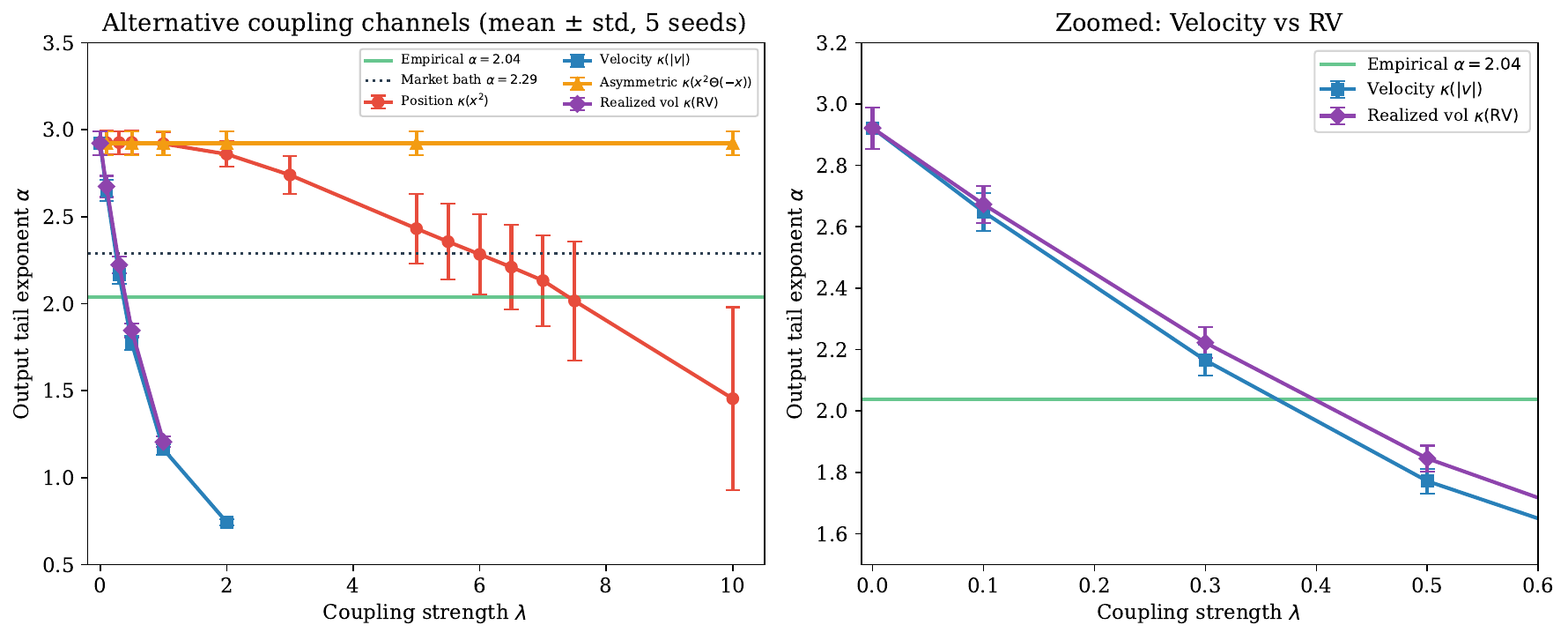}
\caption{Alternative multiplicative channels (5-seed mean $\pm$ combined error). Left: output tail exponent versus coupling strength for four channels over the full range $\lambda \leq 10$. Velocity and realized volatility reach the empirical target at $\lambda \approx 0.36$ and $\lambda \approx 0.40$, while the position channel requires $\lambda \approx 7.40$. The asymmetric channel is flat at the additive baseline because its downside gate never opens. Right: the same velocity and realized-volatility curves over $\lambda \leq 0.6$, the range in which both crossings occur.}
\label{fig:channels}
\end{figure}

To see whether position coupling is empirically plausible, we calibrate $\lambda$ from 60-day rolling betas regressed against normalized squared price displacement (Appendix~\ref{app_leverage}). The empirical values are $\lambda_{\text{eff}} = 0.030$ (DAL), 0.045 (UAL), 0.079 (LUV), more than two orders of magnitude below the value of $\lambda \approx 7.4$ at which this channel reaches the target (Figure~\ref{fig:channels}). The reason is physical and can be understood analytically.

In the double well $U = -ax^2 + bx^4$, the minima are at $x_0 = \pm\sqrt{a/(2b)}$ and the effective spring constant near each minimum is $k_{\text{eff}} = U''(x_0) = 4a$. The coordinate spends most of its time near $\pm x_0$, where $x^2 \approx x_0^2$. The position multiplier at the typical state is therefore
\begin{equation}
1 + \lambda \frac{x_0^2}{\langle x^2 \rangle} \approx 1 + \lambda \frac{x_0^2}{x_0^2 + \sigma_x^2},
\end{equation}
where $\sigma_x^2$ is the local fluctuation variance around the minimum, measured in the additive no-FDT baseline. In our calibration, $\sigma_x^2 \approx 2.5\,x_0^2$, giving a sensitivity of only $x_0^2/\langle x^2 \rangle \approx 0.29$ per unit $\lambda$. At the empirical $\lambda_{\text{eff}} \approx 0.05$, the multiplier deviates from unity by only $\sim$1.4\%, and the system remains quasi-linear.

For velocity coupling, the multiplier is $1 + \lambda\,|v|/\sigma_v$. Since $v$ fluctuates around zero, $|v|$ ranges from 0 to several $\sigma_v$. For a Gaussian velocity distribution, $\langle |v| \rangle = \sqrt{2/\pi}\,\sigma_v \approx 0.80\,\sigma_v$, and the 95th percentile of $|v|/\sigma_v$ is $\approx 1.65$. The sensitivity to $\lambda$ is therefore $0.80$ on average and $1.65$ at the extremes, compared to $0.29$ for position. The ratio of extreme velocity sensitivity to position sensitivity is $\approx 5.7$. The two channels are directly comparable in $\lambda$ because both normalizing quantities are of order unity by construction, and the mean multiplier at $\lambda = 1$ is $2.16$ for position against $2.80$ for velocity.

Financial stress does not primarily operate through slow anchor displacements, it acts on the fast timescale of returns and instantaneous volatility. We test three alternative channels.

\textit{Velocity coupling:}
\begin{equation}
\kappa_i(\mathbf{v}) = \kappa_{0,i}\!\left(1 + \lambda\,\frac{|v_i|}{\sigma_{v,i}}\right),
\end{equation}
which amplifies driving when the price moves rapidly (Figure~\ref{fig:channels}). The output exponent falls steadily from the additive baseline, reaching $2.65$, $2.17$, $1.77$, $1.16$ and $0.74$ at $\lambda = 0.1$, $0.3$, $0.5$, $1$ and $2$, and crossing the empirical target of $2.04$ at $\lambda \approx 0.36$ (5-seed average at $\Dt = 0.01$). The channel remains bounded at $\lambda = 2$ but every seed overflows at $\lambda = 3$, so the onset of runaway lies between those two values. We diagnose runaway by the state variables becoming non-finite during the run, which is a coarse criterion and gives a bracket rather than a threshold (Appendix~\ref{app_baoab}). This is a property of the model rather than of the integrator. When the multiplier grows without bound with the state variable, a large excursion increases the driving, which increases the excursion further, and beyond some coupling strength the loop does not close. The two fast channels behave this way above their own thresholds, while the position channel remains bounded across the whole range we swept. In each case the target is reached below the threshold, by a factor of about seven for velocity and about four for realized volatility.

\textit{Realized-volatility coupling:}
\begin{equation}
\kappa_i(t) = \kappa_{0,i}\!\left(1 + \lambda\,\frac{\mathrm{RV}_i(t)}{\sigma_{\mathrm{RV},i}}\right),
\end{equation}
where $\mathrm{RV}_i(t)$ is the rolling realized volatility over a backward window of physical duration $\delta t_{\text{RV}} = 0.05$ time units (five steps at baseline $\Dt = 0.01$). This channel tracks the velocity channel closely across the whole sweep, giving $2.67$, $2.22$, $1.85$ and $1.21$ at $\lambda = 0.1$, $0.3$, $0.5$ and $1$. It crosses the empirical target at $\lambda \approx 0.40$, remains bounded at $\lambda = 1$ and overflows at $\lambda = 2$, so its runaway onset lies between those two values.

\textit{Asymmetric downside coupling:}
\begin{equation}
\kappa_i(\mathbf{x}) = \kappa_{0,i}\!\left(1 + \lambda\,\frac{x_i^2}{\langle x_i^2\rangle}\,\Theta(-x_i)\right),
\end{equation}
which reflects the asymmetric leverage effect \citep{Black1976,Ang2006,Ang2009}, downside drops increase volatility while upside rallies do not. This channel produces no effect at all in our system. The output exponent is $2.92$, the additive baseline, at every coupling strength from $\lambda = 0.1$ to $\lambda = 10$ (Figure~\ref{fig:channels}). The reason is that the gate $\Theta(-x_i)$ never opens. The coordinate starts in one well and the barrier is high enough relative to the driving that it does not cross zero, so the downside condition is never met and the multiplier stays at unity. The channel is therefore untested here rather than shown to be ineffective, and testing it would require a configuration in which the coordinate visits both wells.

The pattern across these channels is consistent. The state variable through which the coupling acts matters as much as the strength of the coupling. Position coupling reaches the target at $\lambda \approx 7.4$, while the velocity and realized-volatility channels reach it at $\lambda \approx 0.36$ and $\lambda \approx 0.40$, roughly twenty times smaller. The position channel does nothing at all until $\lambda \approx 2$, whereas both fast channels move the exponent immediately. A multiplier that is frozen over the window the filter averages across rescales the noise without reshaping it, and a large coupling is needed before it has any effect. A multiplier that varies within that window amplifies the individual extreme draws before they are averaged. The analytical comparison of sensitivities given above yields a ratio of $5.7$, so it captures the direction and the mechanism but understates the size, since it compares typical and extreme states of each variable in isolation and does not account for the feedback of the coupling on the trajectory itself.

One caveat is important. Only the position-channel $\lambda$ is calibrated from independent empirical data (rolling-beta regressions). The velocity and RV values $\lambda \approx 0.36$ and $\lambda \approx 0.40$ are the coupling strengths at which the simulated tail exponent matches the empirical target. They are not independently estimated from data. A proper test would require defining an empirical mapping such as $E[\beta_t \mid |v_t|]$ or $E[\beta_t \mid \mathrm{RV}_t]$ and extracting $\lambda$ from that conditional relation. The volatility feedback correlations of 0.39--0.50 (Appendix~\ref{app_leverage}) are consistent with the existence of such a mapping but do not by themselves identify $\lambda$. We return to this limitation in the discussion.

\subsection{Inter-Asset Coupling and Heston Comparison}

\begin{figure}[ht]
\centering
\includegraphics[width=0.55\textwidth]{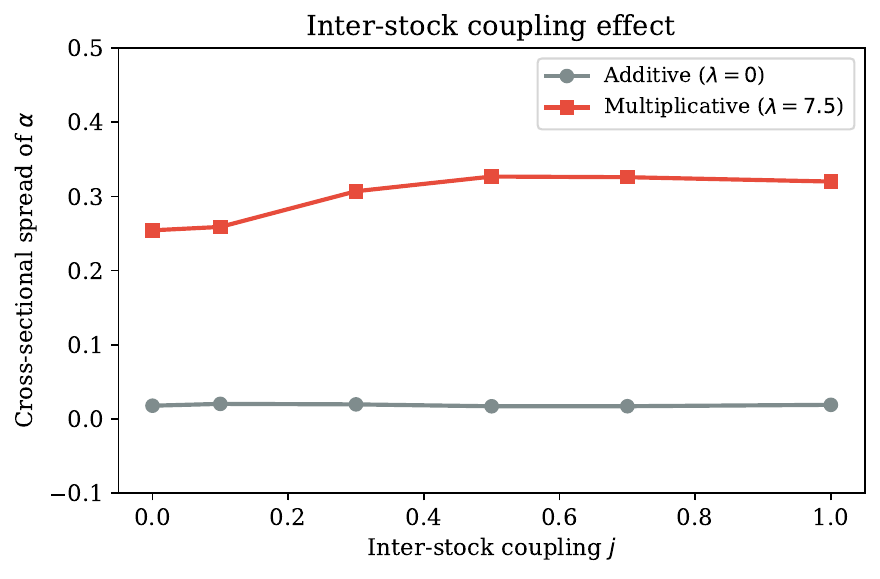}
\caption{Inter-stock coupling $J$ matters only with multiplicative noise. The additive spread stays near $0.02$ at every $j$, while the multiplicative spread at $\lambda = 7.5$ rises from $0.25$ to about $0.33$ and then levels off.}
\label{fig:coupling}
\end{figure}

In the additive regime ($\lambda = 0$), varying $J_{ij}$ from 0 to 1 produces no discernible variation in marginal tail exponents (spread below 0.02, Figure~\ref{fig:coupling}). Under multiplicative coupling at $\lambda = 7.5$, where the position channel reaches the target, the picture changes. The spread is $0.25$ at $j = 0$, rises to $0.33$ by $j = 0.5$, and is flat thereafter. Multiplicative feedback magnifies structural differences in market betas into stock-specific tail distributions.

For context, we compare with the Heston stochastic volatility model \citep{Heston1993}, in which time-varying variance breaks the identical-distribution assumption and produces non-Gaussian finite-horizon returns. With hand-chosen parameters ($\kappa = 1$, $\sigma_v = 2\sigma_{\text{mkt}}$, $\rho = -0.7$), the Heston output gives $\alpha = 1.77$ and kurtosis 5.6, while our position-channel model at $\lambda = 7.5$ gives $\alpha = 1.99$ and excess kurtosis $25.2$. This comparison is qualitative, not apples-to-apples. The Heston parameters are not calibrated by maximum likelihood to the same data and Hill-estimator criterion, and the successful Langevin channels are velocity and RV at $\lambda \approx 0.4$, not position at $\lambda = 7.5$. The structural difference is that Heston variance is autonomous and governed by its own SDE, while the Langevin model's volatility is constrained by the coordinate trajectory within the potential well. When generalized to velocity or RV coupling, the Langevin model produces comparable tail exponents at substantially smaller coupling strengths.

\section{Collective Dynamics and Three-Body Structure}
\label{sec_3body}

We now sweep the inter-stock coupling scale $j \in [0, 1]$ with position coupling at $\lambda = 7.5$, the strength at which that channel reaches the empirical target, and examine the collective properties of the three-body system.

\begin{figure}[ht]
\centering
\includegraphics[width=0.85\textwidth]{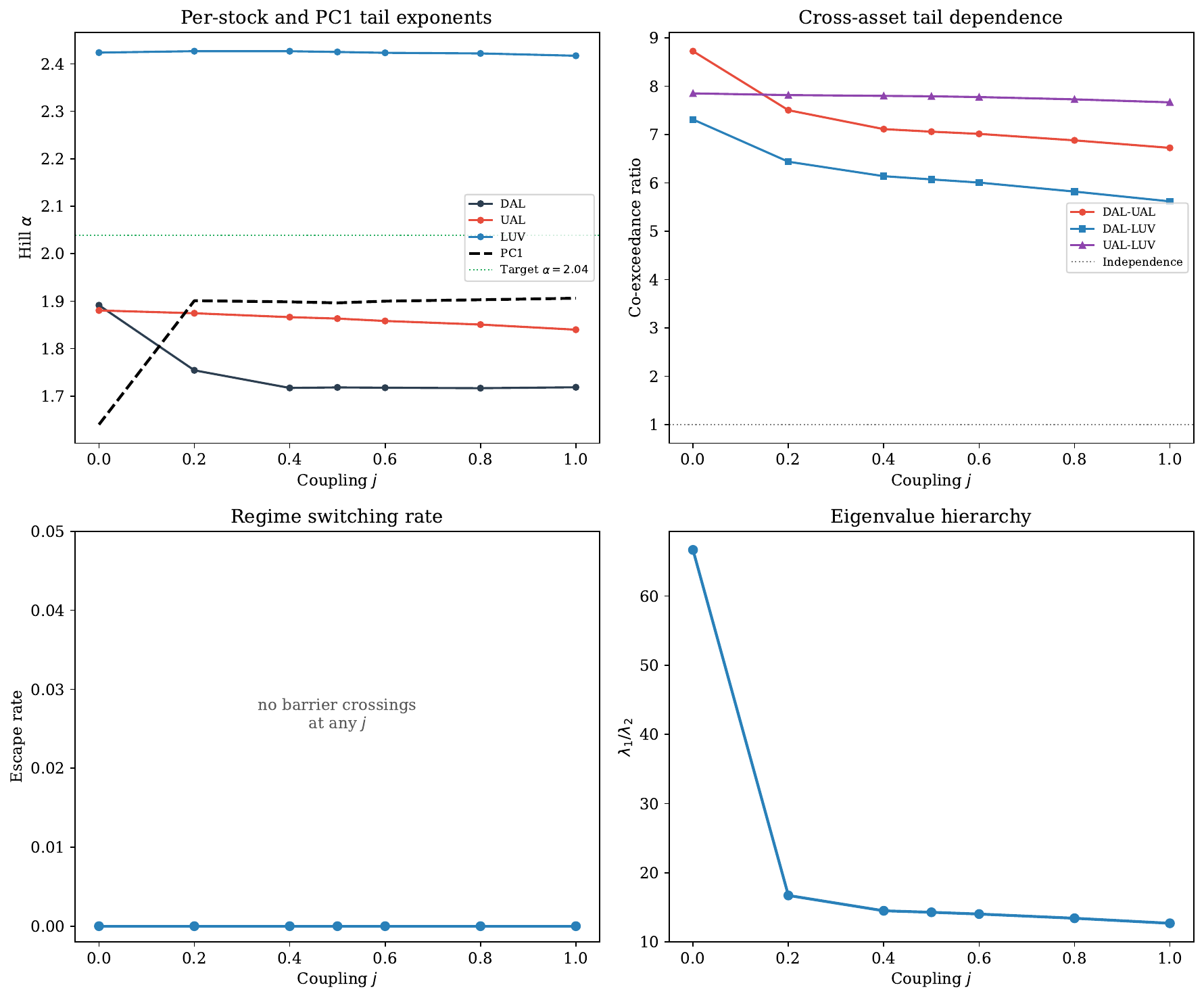}
\caption{Three-body structure at $\lambda = 7.5$. Top left: per-stock and PC1 tail exponents versus the inter-stock coupling $j$. Top right: pairwise co-exceedance ratios. Bottom left: rate of sign changes of the detrended coordinate, which is zero at every $j$. Bottom right: eigenvalue hierarchy of the increment covariance.}
\label{fig:3body}
\end{figure}

\textbf{Marginal tails are set by per-stock parameters.} Across the full range of $j$, individual asset tail exponents remain remarkably constant, with DAL between $1.72$ and $1.89$, UAL between $1.84$ and $1.88$, and LUV steady at $2.42$ (Figure~\ref{fig:3body}, top left). Direct inter-stock coupling does not dictate marginal exponents. The value of $j$ can be varied over its full range without moving them. The ordering across stocks is not, however, a simple monotone function of market beta. DAL has the heaviest tail at $1.73$ despite having neither the largest nor the smallest beta, and LUV has the smallest beta ($1.09$) together with the thinnest tail at $2.38$, while under the dimensionless couplings actually integrated ($K_i = 61.5, 41.4, 23.9$, Table~\ref{tab_scaled}) the ordering is different again. The marginal exponents therefore reflect the joint action of coupling strength, barrier height and relaxation time, and we do not claim a single-parameter explanation for them.

\textbf{Fat-tailed collective modes.} The first principal component (PC1) is the collective market mode. It has $\alpha \approx 1.90$, while the mean marginal exponent is $\alpha \approx 2.00$ (Figure~\ref{fig:3body}, top left). The collective mode is therefore slightly heavier-tailed than the average individual stock. The difference is small and comparable to the uncertainty on the individual exponents, so we do not draw a conclusion about diversification from it. The value at $j = 0$ is lower, at $1.64$, and settles near $1.90$ once $j$ exceeds $0.2$.

\textbf{Tail dependence from shared driving.} We compute the extreme-magnitude co-exceedance ratio, defined as the joint probability of two assets simultaneously exceeding their 90th percentile of $|r|$, divided by the product of their marginal probabilities (Figure~\ref{fig:3body}, top right). We use $|r|$ here because co-exceedance is a statement about joint extreme \emph{magnitude}, irrespective of sign. This is deliberately a different convention from the one-sided right-tail Hill exponents reported elsewhere in the paper (Section~\ref{sec_data}). The two statistics are not compared with one another. At the baseline coupling $j = 0.5$ the model gives ratios of 7.8 (UAL-LUV), 7.1 (DAL-UAL), and 6.1 (DAL-LUV). The ratios fall slowly as $j$ increases, by about one to two units across the full range for the two pairs involving DAL and hardly at all for UAL-LUV. The empirical ratios from actual DAL/UAL/LUV returns are 6.7, 5.7, and 5.1 respectively. The model now exceeds the observed clustering on all three pairs rather than falling short of it. Since every stock is driven by the same bath with no idiosyncratic component, the shared-bath construction represents an upper bound on common-factor dependence, and real returns carry firm-specific variation that weakens the joint exceedance. This dependence persists at $j = 0$ (zero direct coupling). It is a structural feature of the shared-bath formulation, not an emergent many-body effect. Common-factor stochastic volatility models can also produce cross-asset dependence. The distinction is that the open-systems framework does so through a single shared noise driver without an explicit correlation matrix.

\textbf{Absence of barrier crossing.} We also measured the rate at which the detrended coordinate changes sign, which is the rate at which a stock switches between the two wells. No crossings occur for any of the three stocks at any value of $j$ (Figure~\ref{fig:3body}, bottom left). At the calibrated barrier heights and the driving amplitude used here, the coordinate remains in the well it starts in for the whole of every run. The double well therefore contributes its confinement to the dynamics, which is what the coupling-channel argument of Section~\ref{sec_stage4} requires, but it does not contribute regime switching. Any analysis of escape synchronization would need either a lower barrier or a stronger drive, and we do not attempt one here.

\textbf{Eigenvalue hierarchy.} The increment covariance matrix is dominated by a single eigenvalue at every coupling strength, but the degree of dominance depends on $j$ (Figure~\ref{fig:3body}, bottom right). The ratio of the first eigenvalue to the second is $67$ at $j = 0$, falls steeply to about $17$ by $j = 0.2$, and then flattens, reaching $14$ at the baseline $j = 0.5$ and $13$ at $j = 1$. The dominance is therefore strongest when there is no direct inter-stock coupling at all, which is consistent with the shared bath rather than $J_{ij}$ being what aligns the three coordinates. Adding direct coupling introduces structure that differentiates them slightly. In all cases the dynamics collapse onto an effective one-dimensional manifold driven by the common bath. The orthogonal fluctuations are small and arise from the differing coupling constants and barrier heights, since the model contains no idiosyncratic driving.

\section{Discussion}
\label{sec_discussion}

The four stages tell a coherent story. The Caldeira-Leggett model is mathematically consistent, but its premise of a Gaussian equilibrium reservoir is not supported by financial data. Replacing the thermal bath with empirical non-Gaussian returns does not preserve the tail exponent \emph{as measured by the Hill estimator at 5--20\% thresholds}, because the linear Langevin impulse response averages over the relaxation timescale. Two distinct things contribute. The empirical bath has finite variance and, under iid resampling, bounded support, so it is in the Gaussian domain of attraction and averaging genuinely Gaussianizes it. Separately, and more generally, only L\'evy-stable inputs satisfy Eq.~\eqref{eq_stable} and so reproduce their shape exactly under the filter. Non-stable heavy-tailed inputs show a finite-threshold estimator bias even when their asymptotic index is preserved. We claim the second effect only at the level of the estimator, not as a statement about asymptotic tail indices.

To overcome this attenuation we make the noise coupling state-dependent. The key insight is that \emph{which} state variable the coupling depends on matters as much as how strong it is. Position is the natural financial variable, but coupling to it is inefficient because the coordinate is slow and confined. Coupling to velocity or realized volatility is efficient because those variables fluctuate on the fast timescale where return shocks occur, amplifying extreme events before the filter can average them away. The velocity and realized-volatility coefficients are not independently calibrated from data, and we return to that limitation below.

These results also speak directly to the econophysics literature. Earlier studies attributed fat tails to quantum corrections layered on top of a linear equilibrium bath \citep{Meng2014,Meng2019}. Our analysis shows that the classical additive limit already raises the measured exponent through finite-time averaging, so quantum corrections would need to overcome this baseline bias in any comparison made with the same finite-threshold estimator. This suggests that future modeling in the open-systems tradition should focus on non-equilibrium state-dependent dynamics rather than equilibrium baths with quantum overlays.

\subsection*{Scope and Limitations}

The three-asset airline system is a proof of concept, not evidence for general many-body behavior. Three correlated stocks sharing a single market factor will necessarily exhibit a dominant collective mode. The eigenvalue ratio, which ranges from $67$ at zero inter-stock coupling to $13$ at the largest, is expected and does not establish a new physical principle. Scaling to tens or hundreds of assets with heterogeneous correlations would be needed to make broader claims. Four observations from this controlled system may nonetheless be useful.

First, shared baths generate cross-system tail dependence that pairwise physical coupling does not enhance. This is a structural feature of the shared-bath formulation. Second, marginal tail exponents are determined by individual coupling constants and are insensitive to the inter-system coupling, which can be varied over its full range without moving them. Third, for the tested model, finite sample size, filter width, and Hill protocol, the $\alpha = 2$ threshold provides a practical guideline for the \emph{measured} exponent. L\'evy-stable additive coupling preserves the estimate for $\alpha < 2$. Multiplicative coupling is needed for finite-variance baths and, at these thresholds, also for non-stable heavy-tailed baths below 2, whose asymptotic index survives filtering even though the estimate does not. Fourth, the multiplicative Langevin framework retains structural coordinates such as inertia, damping and potential landscapes that pure stochastic-volatility models lack, which in principle allows barrier crossing and collective synchronization to be studied in the same dynamical framework, although at the barrier heights calibrated here no crossings occur.

Several limitations bear on the strength of these conclusions. The study is entirely in-sample, using the same historical data to calibrate parameters and assess tail reproduction. This establishes model capability rather than predictive power, so the coupling-channel timescale insight should be read as a mechanism, not a validated forecast. The velocity and RV coupling parameters are not independently calibrated from data. Only the position channel is empirically anchored. This means the specific fitted values $\lambda \approx 0.36$ and $\lambda \approx 0.40$ are model outputs, not measurements, though the qualitative finding that fast channels outperform slow channels rests on the analytical sensitivity argument and does not depend on the exact values. The Heston benchmark is not on equal footing, so the comparison is structural rather than quantitative. The empirical tail exponent is an aggregate finite-sample value, not decomposed across regimes or tail directions. The double-well potential and Kramers relation are phenomenological constructions. Future work should address out-of-sample validation, larger asset universes, independent calibration of all coupling channels, and a properly calibrated common-factor Heston benchmark.

\section{Conclusion}

For the additive Langevin configurations examined here, the empirical airline target of $\bar{\alpha} \approx 2.04$ is not reproduced, because linear impulse-response filtering raises the finite-threshold Hill estimate above that of the input for non-stable bath distributions, and because the empirical bath, having finite variance and bounded resampling support, is additionally Gaussianized by the averaging. Neither statement asserts that an asymptotic power-law index is destroyed. The additive baseline sits at $\hat{\alpha} \approx 2.94$, far from the target. Making the noise coupling state-dependent breaks this averaging. The efficiency of the break depends critically on the timescale of the state variable. Slow position coupling reaches the target at $\lambda \approx 7.4$ and leaves the exponent unchanged until $\lambda \approx 2$, while the fast velocity and realized-volatility channels reach it at $\lambda \approx 0.36$ and $\lambda \approx 0.40$ and move the exponent from the smallest coupling tested. Both fast channels run away at larger coupling, between $\lambda = 2$ and $3$ for velocity and between $1$ and $2$ for realized volatility, so in both cases the target is reached well below the onset. The shared-bath architecture produces multi-asset tail clustering with co-exceedance ratios of 7--9 at zero direct coupling, which exceeds the observed clustering, while the collective mode and the mean of the individual stocks have tail exponents that are close to one another. These results suggest that non-equilibrium Langevin systems with fast multiplicative feedback provide a physically grounded and empirically testable framework for financial dynamics, though the equilibrium Caldeira-Leggett form does not apply.

\begin{acknowledgments}
The author acknowledges financial time series data from Yahoo Finance, cryptocurrency trade data from Binance, and limit order book data from LOBSTER.
\end{acknowledgments}

\appendix

\section{Non-Dimensionalization and Averaging Width}
\label{app_scaling}

The coordinate $x_i$ is a dimensionless detrended log-price. We take $m_i$ dimensionless ($[m]=1$), so $[\gamma] = \text{day}^{-1}$, $[J]=[U]=\text{day}^{-2}$, $[\kappa]=1$. The stochastic forcing is $\kappa_i\xi(t)$ with $\xi(t) = a_0\,\epsilon(t)$, where $\epsilon(t)$ is the dimensionless empirical-return draw and $a_0$ carries the physical scale, $[a_0] = \text{day}^{-2}$. Introducing $X_i = x_i/\sigma_{x_i}$ and $T = t/t_0$ with $t_0 = m_{\text{ref}}/\gamma_{\text{ref}}$, and dividing by $m_{\text{ref}}\sigma_{x_i}/t_0^2$, yields
\begin{equation}
M_i \ddot{X}_i = -\frac{\partial \tilde{U}}{\partial X_i} - \sum_j \tilde{J}_{ij} X_j - \Gamma_i \dot{X}_i + K_i \,\epsilon(T),
\label{eq_scaled}
\end{equation}
where $M_i = m_i/m_{\text{ref}}$, $\Gamma_i = \gamma_i/\gamma_{\text{ref}}$, $K_i = \kappa_i a_0 m_{\text{ref}}/(\gamma_{\text{ref}}^2\sigma_{x_i})$, $\tilde{J}_{ij} = J_{ij}\sigma_{x_j}m_{\text{ref}}/(\gamma_{\text{ref}}^2\sigma_{x_i})$, $\tilde{U} = U\,m_{\text{ref}}/(\gamma_{\text{ref}}^2\sigma_{x_i}^2)$. Note that the driving variable in Eq.~\eqref{eq_scaled} is the dimensionless draw $\epsilon(T)$, not the dimensional $\xi(T) = a_0\epsilon(T)$, the scale $a_0$ has already been absorbed into $K_i$, and writing $K_i\xi(T)$ would count it twice.

The numerical values follow from the calibrated parameters of Table~\ref{tab_params}. With $m_{\text{ref}} = \langle m_i\rangle = 1.0096\times10^{-4}$ and $\gamma_{\text{ref}} = \langle\gamma_i\rangle = 2.2727\times10^{-4}\,\text{day}^{-1}$, computed from the unrounded calibrated $\gamma_i$ rather than from the rounded entries of Table~\ref{tab_params}, the reference time is $t_0 = m_{\text{ref}}/\gamma_{\text{ref}} = 0.444$ days and the mass ratios are $M_{\text{DAL}} = 0.63$, $M_{\text{UAL}} = 0.87$, $M_{\text{LUV}} = 1.50$. We fix the amplitude scale by the convention
\begin{equation}
a_0 = \gamma_{\text{ref}}^2/m_{\text{ref}} = 5.115\times10^{-4}\ \text{day}^{-2},
\end{equation}
which is the choice that makes the dimensionless drive in Eq.~\eqref{eq_scaled} the raw empirical return itself, and reduces the coupling to $K_i = \kappa_i/\sigma_{x_i}$. Finally, we set $M_i = 1$ for all assets, which is implemented by dividing Eq.~\eqref{eq_scaled} through by $M_i$. This rescales the remaining coefficients by $1/M_i$, so that the integrated coupling is
\begin{equation}
K_i \,= \frac{\kappa_i}{\sigma_{x_i}}\cdot\frac{1}{M_i} \,= \frac{\kappa_i\,m_{\text{ref}}}{m_i\,\sigma_{x_i}} .
\label{eq_Ki}
\end{equation}
Substituting $\kappa_i = (1.341, 1.534, 1.089)$, $m_i = (6.398, 8.735, 15.157)\times10^{-5}$ and $\sigma_{x_i} = (0.0344, 0.0428, 0.0304)$ into Eq.~\eqref{eq_Ki} reproduces the values $K_i = 61.50, 41.41, 23.90$ of Table~\ref{tab_scaled} exactly. The damping is likewise rescaled, but is then overridden by the imposed common width $\Gamma_{\text{eff}} = 1/\tau = 3.33$ ($\tau = 0.3$, $n_{\text{avg}} = \tau/\delta t_{\text{bath}} = 30$ at $\delta t_{\text{bath}} = 0.01$), which is a modeling choice rather than a calibrated quantity.

\section{Empirical Parameter Estimation}
\label{app_params}

\begin{table}[ht]
\centering
\caption{Parameter sources and calibration status.}
\label{tab_param_sources}
\begin{tabular}{lll}
\toprule
Parameter & Source & Status \\
\midrule
$\kappa_i$ (market beta) & OLS on market returns & Empirically estimated \\
$R_i^2$ (variance fraction) & Market regression & Empirically estimated \\
$m_i, \gamma_i$ (mass, damping) & OU-inspired mapping & Empirically anchored/model-dependent \\
$\dU$ (barrier height) & Kramers ansatz & Phenomenological estimate \\
$J_{ij}$ (interaction) & Cross-correlation of prices & Empirically anchored \\
$j$ (interaction scale) & Interaction sweep & Free/control parameter \\
$\Gamma_{\text{eff}}$ (effective damping) & Imposed common width & Modeling choice \\
$\lambda_x$ (position coupling) & Rolling-beta regression & Empirically estimated \\
$\lambda_v, \lambda_{\text{RV}}$ (velocity/RV) & Tail matching & Fitted model parameter \\
$M_i$ (dimensionless mass) & Set to 1 & Modeling choice \\
\bottomrule
\end{tabular}
\end{table}

The market beta $\kappa_i$ is the OLS slope of airline returns against the S\&P 500. The ratio $m_i/\gamma_i$ follows from $\rho(\Delta t_{\text{lag}}) = e^{-\gamma_i\Delta t_{\text{lag}}/m_i}$ with $\Delta t_{\text{lag}} = 1$ day, giving $m_i/\gamma_i = -\Delta t_{\text{lag}}/\ln\mathrm{ac}_1^{(v)}$. The autocorrelation fixes $m/\gamma$, not $m$ and $\gamma$ separately. $\gamma_i = \kappa_i^2\sigma_{\text{mkt}}^2/\sigma_i^2$ is a phenomenological normalization. The inter-stock coupling uses empirical cross-correlations ($\rho_{12} = 0.88$, $\rho_{13} = 0.72$, $\rho_{23} = 0.69$), with $\sum_{i<j} J_{ij} = j\cdot 3\langle\dU_{\text{per}}\rangle$ and $j = 0.5$ baseline. The barrier uses the Kramers relation $\dU_{\text{coll}} = -kT\ln(k_{\text{coll}}/k_0)$ on regime-switching frequency over a 20-day window. The Kramers relation assumes near-equilibrium stochastic activation over a barrier, where the escape rate is governed by thermal fluctuations at a well-defined temperature. The system studied here is non-equilibrium, driven by empirical market returns rather than a thermal reservoir, so the Kramers ansatz is not formally valid in this context. The barrier height should be read as an effective scale inferred from the observed switching rate under a Kramers-style inversion, not as a measurement of a physical potential barrier. This is a phenomenological construction, not an empirically established financial physics. It should also be noted that the calibration target is not reproduced by the calibrated model. The barrier is fitted so as to match the switching rate observed in the detrended empirical series, but the simulated coordinate does not cross between the wells at any coupling strength we tested (Section~\ref{sec_3body}). One might expect the ratio of the barrier to the mean kinetic energy to explain this, but it does not. At $\lambda = 7.5$ that ratio is $0.34$, $0.12$ and $1.09$ for the three stocks, so for two of them the barrier sits below the mean kinetic energy, which would imply frequent crossings, while the measured crossing rate is zero. The reason is that the position channel amplifies the driving in proportion to $x_i^2$, so the noise is strongest when the coordinate is far from the origin and weakest near the barrier, and it therefore drives the coordinate outward rather than across. A single effective temperature cannot represent noise that is correlated with position in this way, which is why we quote the barrier as a model parameter and not as a ratio to a thermal scale.

\begin{table}[ht]
\centering
\caption{Calibrated physical parameters. The barrier is quoted as $\tilde{\dU}_{\text{per}}$, its value in the dimensionless units the integrator uses (Appendix~\ref{app_scaling}), rather than as a ratio to a temperature. Stages~3 and 4 carry no thermostat and therefore no temperature, and the text preceding this table explains why an effective temperature is not a usable substitute here.}
\label{tab_params}
\begin{tabular}{lccc}
\toprule
Parameter & DAL & UAL & LUV \\
\midrule
$\kappa$ & 1.341 & 1.534 & 1.089 \\
$R^2$ & 0.332 & 0.288 & 0.272 \\
$m$ ($\times 10^{-5}$) & 6.40 & 8.74 & 15.16 \\
$\gamma$ ($\times 10^{-4}$) & 2.30 & 3.01 & 1.52 \\
$\tau_{\text{phys}}$ (days) & 0.28 & 0.29 & 1.00 \\
$\tilde{\dU}_{\text{per}}$ (scaled) & 0.054 & 0.031 & 0.035 \\
$\sigma_{x_i}$ & 0.0344 & 0.0428 & 0.0304 \\
\bottomrule
\end{tabular}
\end{table}

\begin{table}[ht]
\centering
\caption{Dimensionless integrator parameters.}
\label{tab_scaled}
\begin{tabular}{lccc}
\toprule
Parameter & DAL & UAL & LUV \\
\midrule
$K_i$ & 61.5 & 41.4 & 23.9 \\
$\Gamma_{\text{eff}}$ & 3.33 & 3.33 & 3.33 \\
$M_i$ & 1.00 & 1.00 & 1.00 \\
\bottomrule
\end{tabular}
\end{table}

\section{The BAOAB Numerical Integration Scheme}
\label{app_baoab}

We use the BAOAB splitting scheme \citep{Leimkuhler2013}, half-step kicks (B), half-step drifts (A), an Ornstein-Uhlenbeck update (O), a second drift, and a final kick. In Stage~1 the O step integrates both deterministic friction and Gaussian diffusion as in the standard equilibrium scheme. In Stages~3 and 4 the Gaussian thermal noise is removed and only deterministic friction is applied, with empirical driving entering through the kicks. The system is non-equilibrium because the empirical drive is not tied to the friction by the FDT. The normalization statistics used in the multiplicative coupling ($\langle x^2 \rangle$ and $\sigma_v$) are computed from no-FDT calibration runs, consistent with the non-equilibrium dynamics of the actual simulation.

\subsubsection{Bath-refresh convention and continuum limit}

Drawing a fresh empirical return at every integrator step with $C(\Dt) = \Dt$ gives $\mathrm{Var}(\sum \Dt\,\xi_n) = T\,\sigma_\xi^2\,\Dt \to 0$ as $\Dt \to 0$, so the noise would vanish. We therefore separate the bath-refresh timescale $\delta t_{\text{bath}}$ from the integrator timestep $\Dt$, each draw is held for $n_{\text{hold}} = \delta t_{\text{bath}}/\Dt$ steps, giving impulse $\delta t_{\text{bath}}\,\kappa\,\xi$ per bath interval, independent of $\Dt$. The kick is
\begin{equation}
p_{n+1/2} = p_n + \frac{\Dt}{2}F(x_n) + \Dt\,\kappa(\mathbf{x}_n, \mathbf{v}_n)\,\xi_{\lfloor n/n_{\text{hold}}\rfloor}.
\label{eq_kick}
\end{equation}
We set $\delta t_{\text{bath}} = 0.01$ ($n_{\text{hold}} = 1$ at baseline). In multiplicative mode, $\kappa$ is evaluated at the midpoint $\mathbf{x}_{n+1/2} = \mathbf{x}_n + \Dt\,\mathbf{v}_n/2$ (BAOAB midpoint prescription). The RV window has fixed physical duration $\delta t_{\text{RV}} = 0.05$. Stability, $\Dt\cdot\omega \approx 0.003$. Where we report that a channel runs away above some coupling, the criterion is that the state variables become non-finite at some point during the run, checked at every step. This detects overflow rather than testing stationarity directly, so it brackets the onset between the largest coupling at which all seeds complete and the smallest at which any seed overflows, and we quote that bracket rather than a single threshold.

\subsection{Timestep Convergence}
\label{sec_timestep}

We test $\Dt = 0.01, 0.005, 0.0025$ (evenly dividing $\delta t_{\text{bath}} = 0.01$), holding fixed $\tau = 0.3$, $\delta t_{\text{bath}}$, stochastic intensity, $\delta t_{\text{RV}} = 0.05$, and observation horizon $h = 0.1$ (output stride $n_{\text{save}} = h/\Dt$). $n_{\text{avg}} = 30$ at every resolution.

\begin{table}[ht]
\centering
\caption{Additive convergence ($n_{\text{avg}} = 30$, $h = 0.1$, 3-seed mean $\pm$ std).}
\label{tab_timestep}
\begin{tabular}{lccc}
\toprule
$\Dt$ & $n_{\text{step}}$ & $n_{\text{hold}}$ & $\hat{\alpha}$ \\
\midrule
0.0100 & 30 & 1 & $2.92 \pm 0.02$ \\
0.0050 & 60 & 2 & $2.92 \pm 0.02$ \\
0.0025 & 120 & 4 & $2.93 \pm 0.03$ \\
\bottomrule
\end{tabular}
\end{table}

\begin{table}[ht]
\centering
\caption{Multiplicative convergence ($\lambda_v = 0.36$, $\lambda_{\text{RV}} = 0.40$, $h = 0.1$, 3-seed mean $\pm$ std). Each channel is tested at the coupling strength where it reaches the empirical target.}
\label{tab_timestep_mult}
\begin{tabular}{lcc}
\toprule
$\Dt$ & $\hat{\alpha}$ (velocity) & $\hat{\alpha}$ (RV) \\
\midrule
0.0100 & $2.06 \pm 0.06$ & $2.04 \pm 0.07$ \\
0.0050 & $2.03 \pm 0.09$ & $2.03 \pm 0.07$ \\
0.0025 & $2.00 \pm 0.09$ & $2.03 \pm 0.07$ \\
\bottomrule
\end{tabular}
\end{table}

The additive scheme is well converged ($2.92$--$2.93$). Both fast channels are converged to within their uncertainties. The velocity channel drifts from $2.06$ to $2.00$ across the three resolutions and the realized-volatility channel from $2.04$ to $2.03$, so the realized-volatility channel is the more stable of the two, with about a quarter of the drift.

\section{Tail Exponent Estimation Methodology}
\label{app_hill}

Tail exponents use the Hill estimator \citep{Hill1975}, defined as $\hat{\alpha} = [k^{-1}\sum_{i=1}^k\ln(x_{(i)}/u)]^{-1}$, with bootstrap CIs across 5--20\% tail fractions. The estimator is applied to the upper order statistics of the \emph{signed} series, so every reported $\hat{\alpha}$ is a right-tail quantity, and the reported value is the median across the four threshold fractions $k/N \in \{5,10,15,20\}\%$. Empirical targets and simulated outputs are estimated with this identical convention (Section~\ref{sec_data}). The only two-sided statistic in the paper is the co-exceedance ratio of Section~\ref{sec_3body}, which is defined on $|r|$ and is not compared with any $\hat{\alpha}$. For Gaussian data, $\hat{\alpha} \approx 3.0$ is a finite-sample artifact, not a universal reference. For the S\&P 500 ($N = 2669$) it gives $\alpha = 2.29$ with CI $[2.11, 2.52]$. Complementary estimates are MLE Pareto $2.85$ ($p = 0.95$), $2.48$ ($p = 0.04$). Student-$t$ $\nu = 2.61$ (AIC $-17289$ vs.\ $-16350$). Asymmetric tails under the same plateau protocol are $\hat{\alpha}_{\text{right}} = 2.29 \pm 0.20$, $\hat{\alpha}_{\text{left}} = 1.72 \pm 0.15$ (at a single $5\%$ threshold, $2.83$ and $2.35$). Simulations use $500{,}000$ steps with a 20\% burn-in. The channel sweeps use 5 seeds. The inter-asset coupling sweep, the three-body sweep and the timestep-convergence tests use 3. Production runs use the baseline timestep $\Dt = 0.01$ with an output stride of $n_{\text{save}} = 10$ steps, giving $50{,}000$ saved points and $40{,}000$ retained after burn-in. The stride of 10 applies to these baseline runs only. The convergence tests of Appendix~\ref{app_baoab} instead hold the observation horizon fixed at $h = 0.1$ and set $n_{\text{save}} = h/\Dt$, so that the stride is 10, 20 and 40 steps at $\Dt = 0.01$, $0.005$ and $0.0025$ respectively, and the saved series always represents the same physical sampling interval. Uncertainty combines seed variability and bootstrap CI in quadrature. Doubling to $10^6$ steps changes $\hat{\alpha}$ by $< 0.02$.

\section{Bitcoin Colored Bath}
\label{app_btc}

Derived from 21 days of Bitcoin trade records (Binance, 60-second resolution, 30\,240 intervals). Impact propagator, $\widehat{G}(\omega) = S_{rQ}(\omega)/S_{QQ}(\omega)$. Return--flow correlation $+0.76$, kernel $G(\tau) \sim \tau^{-0.084}$. Colored Gaussian noise, convolve white noise with normalized kernel, rescale to S\&P 500 variance. Methodological demonstration only, not the airline equity bath.

\section{Empirical Calibration of the Leverage Effect}
\label{app_leverage}

Position-coupling $\lambda$ from 60-day rolling betas, $\lambda_{\text{eff}} = \mathrm{Cov}(\beta_t, d_t^2)/[\beta_0\,\mathrm{Var}(d_t^2)]$, giving 0.030 (DAL), 0.045 (UAL), 0.079 (LUV). Volatility feedback, $\mathrm{Corr}(|r_t|, \sigma_{t+1}) = 0.39$--$0.50$.

\section*{Declarations}

\noindent\textbf{Funding} The author received no external financial support
for this research. Institutional support and computing facilities were
provided by Mahindra University, Hyderabad.

\vspace{4pt}
\noindent\textbf{Competing interests} The author declares no known competing
financial interests or personal relationships that could have appeared to
influence the work reported in this paper. The author reports that
institutional support was provided by Mahindra University.

\vspace{4pt}
\noindent\textbf{Author contributions} V.N.P. conceived the study, developed
the model, wrote the simulation and analysis code, conducted all numerical
experiments, analysed the results, and wrote and reviewed the manuscript.

\vspace{4pt}
\noindent\textbf{Ethics approval} Not applicable. This work uses publicly
available and commercially licensed market data. No human or animal subjects
were involved and no personally identifiable information was used.

\vspace{4pt}
\noindent\textbf{Availability of data and materials} The daily equity price
series for the three airline stocks and for the S\&P 500 index are publicly
available from Yahoo Finance. The cryptocurrency trade data are publicly
available from the Binance public API. The limit order book data are obtained
from LOBSTER, which is a commercial subscription service, and cannot be
redistributed by the author. All derived quantities reported in the manuscript
can be reconstructed from these sources using the procedure given in
Appendix~\ref{app_params}.

\vspace{4pt}
\noindent\textbf{Code availability} The simulation, calibration, and
figure-generation code underlying the results reported in this manuscript is
available from the author upon reasonable request.

\section*{Declaration of Generative AI and AI-assisted technologies in the
writing process}

During the preparation of this work the author used Claude (Anthropic, Opus 5)
in order to assist with drafting manuscript prose and to check the manuscript
for internal consistency and typographical errors. After using this tool the
author reviewed and edited the content as needed and takes full responsibility
for the content of the publication.

\end{document}